\documentclass{article}

\usepackage[preprint]{neurips_2026}

\usepackage[utf8]{inputenc} 
\usepackage[T1]{fontenc}    
\usepackage{hyperref}       
\usepackage{url}            
\usepackage{booktabs}       
\usepackage{amsfonts}       
\usepackage{nicefrac}       
\usepackage{microtype}      
\usepackage{xcolor}         

\usepackage{algorithm}
\usepackage{algpseudocode}
\usepackage{enumitem}
\usepackage{adjustbox}
\usepackage{graphicx}
\usepackage{float}
\usepackage{fancyvrb}
\usepackage{multirow, makecell}
\usepackage{amsmath}
\usepackage{pifont}
\usepackage{subcaption}
\newcommand{\cmark}{\ding{51}}%
\newcommand{\xmark}{\ding{55}}%

\usepackage{tcolorbox}
\usepackage{tikz}
\usepackage{scalerel}
\usetikzlibrary{shapes.geometric}
\usepackage{wrapfig}

\newif\ifrevision
\revisionfalse

\newcommand{\revision}[1]{%
    \ifrevision
        \textcolor{blue}{#1}%
    \else
        #1%
    \fi
}

\definecolor{WRONG}{HTML}{D03B3B}
\definecolor{PARTIAL}{HTML}{FAB219}
\definecolor{CORRECT}{HTML}{0CA30C}

\title{PARSE: Efficient SPARQL-based Question Answering over Knowledge Graphs with Graph-Grounded Query Refinement}

\author{%
  Sungjun Cho\thanks{Work done during an internship at Amazon Web Services.}\\
  University of Wisconsin-Madison\\
  \texttt{sungjuncho@cs.wisc.edu}\\
  \And
  Shib Dasgupta\\
  Amazon Web Services\\
  \texttt{shibdg@amazon.com}\\
  \And
  Bandish Parikh\\
  Amazon Web Services\\
  \texttt{bandish@amazon.com}\\
  \And
  Jitenkumar Rana\\
  Amazon Web Services\\
  \texttt{jitenkra@amazon.com}\\
  \And
  Jeff Svajlenko\\
  Amazon Web Services\\
  \texttt{jesvajle@amazon.com}\\
  \And
  Rashmi Gangadharaiah\\
  Amazon Web Services\\
  \texttt{rgangad@amazon.com}\\
}

\begin{document}

\maketitle

\begin{abstract}
Prevailing Knowledge Graph Question Answering (KGQA) methods adopt a triple-walking paradigm in which an LLM reads serialized neighbourhoods of the knowledge graph (KG) and decides where to explore next, expanding the explored subgraph over successive inference calls until it can answer.
Inference cost therefore compounds with every hop, and because the answer is generated by the LLM, nothing prevents it from asserting connections that do not exist in the graph.
We present PARSE (Prompt, Annotate, and Repair with Structural Evaluation), a SPARQL-based KGQA framework that replaces multi-call traversal with a single declarative query.
The LLM drafts a SPARQL query from schema-grounded context; a deterministic annotator checks each triple pattern against the KG, flags the lines that fail, and retrieves alternatives that exist in the graph; and the LLM repairs the flagged lines until nothing is flagged or a fixed budget is exhausted.
Because answers are the results of executing the query rather than text generated by the LLM, every answer PARSE returns is grounded in the KG by construction, while capturing the question's intent remains the LLM's responsibility.
Across five Freebase and Wikidata benchmarks, PARSE outperforms Think-on-Graph with the same backbone LLMs by up to +27.8 Hit@1, while requiring $\times$3.9--6.4 fewer LLM calls and $\times$3.2--10.6 less wall-clock time. 
Moreover, 7B-scale models fine-tuned for PARSE outperform Think-on-Graph with a frontier-scale backbone on three of four Freebase benchmarks, suggesting that the interface between the LLM and the KG matters as much as model scale for both accuracy and grounding.

\end{abstract}
\section{Introduction}

Knowledge Graph Question Answering (KGQA) --- answering questions by reasoning over a structured knowledge graph --- has emerged as a central paradigm for grounding Large Language Models (LLMs) in verifiable external knowledge~\cite{(survey)ma2025large}.
LLMs demonstrate strong natural-language understanding and can reason fluently over complex questions, yet their parametric knowledge is static, incomplete on long-tail entities, and prone to hallucination when asked to produce precise factual answers.
A dominant strategy for bridging this gap is to let the LLM interact with the KG through its triples: retrieve a local neighborhood, serialize the subgraph as a list of (subject, relation, object) tuples, and have the model reason over this linearized context to select or generate an answer.
This triple-walking paradigm has produced a growing family of methods, starting with Think-on-Graph (ToG~\cite{(tog)sun2024think}), that differ in exploration strategy~\cite{(tog2)ma2025think, (tog3)wu2025think, (pog)chen2024plan} and in whether the LLM is used as is or trained for traversal~\cite{(rog)luo2024reasoning, (gcr)luo2024graph, (eog)yan2026explore}, but share the same fundamental interface: the LLM reads triples and decides where to explore next.

\begin{figure}[!t]
    \centering
    \includegraphics[trim={0 0 0 50px},clip,width=.9\linewidth]{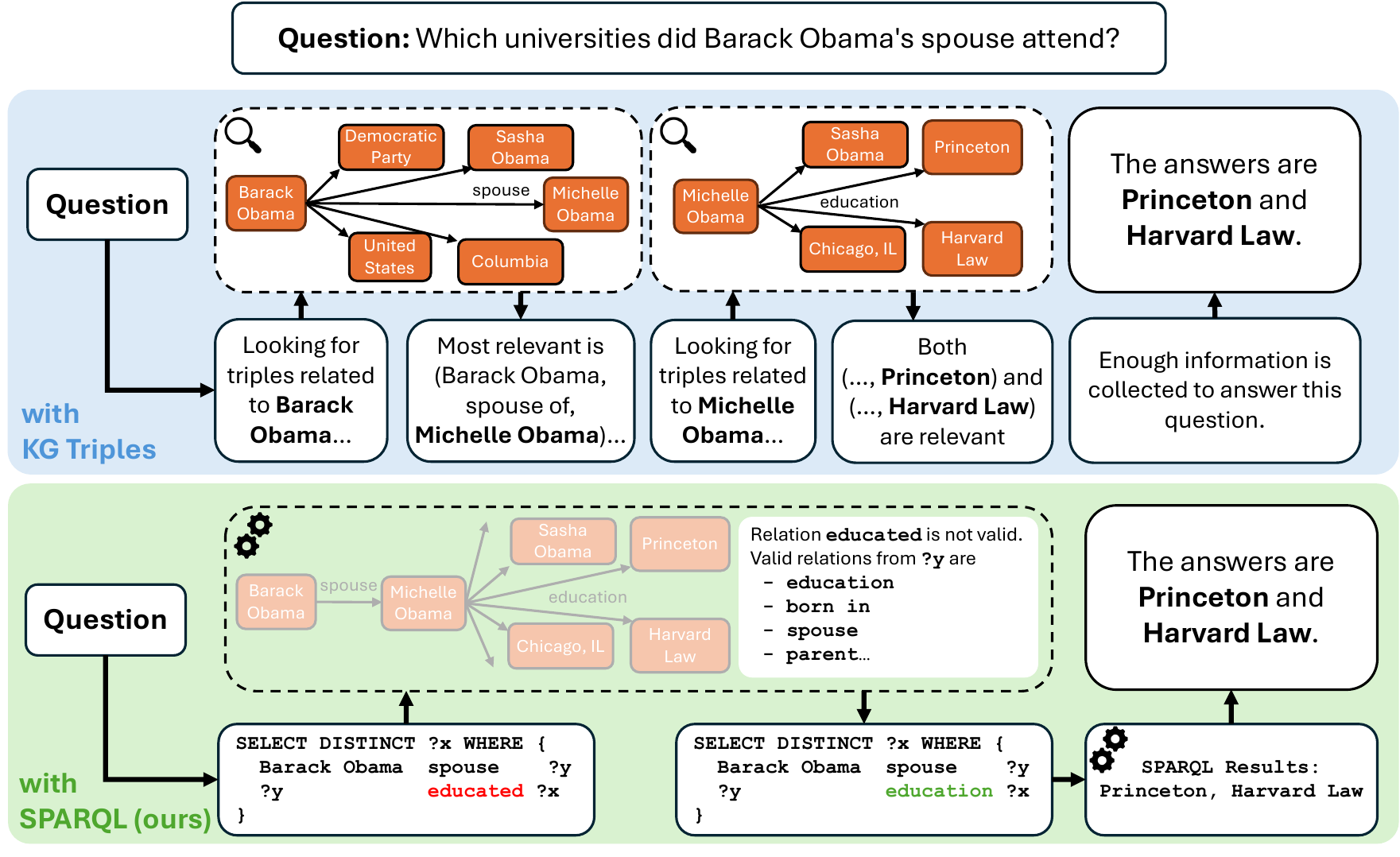}
    \caption{\revision{Two paradigms for answering ``Which universities did Barack Obama's spouse attend?''. (Top) Triple-based KG traversal: at each hop, the LLM receives a serialized KG neighborhood, selects among its triples, and extends a generated reasoning trace. The number of LLM calls grows with reasoning depth, and the trace can assert triples that do not exist in the KG. (Bottom) PARSE: the LLM drafts a SPARQL query; the annotator checks it against the KG, flags the failing line, and lists the relations that actually exist at that position; the LLM repairs the line. The answers are the results of executing the repaired query, and are therefore retrieved from the KG rather than generated.}}
    \label{fig:tog_vs_ours}
    \vspace{-20px}
\end{figure}

However, this triple-walking interface carries two structural costs.
First, the model's output is only softly conditioned on the retrieved triples, and nothing in the generative process prevents the model from asserting connections that do not exist in the graph.
\revision{
We refer to such assertions, a stated (subject, relation, object) triple that is absent from the KG, as \emph{KG hallucinations}. Note this notion is different from general LLM hallucination~\cite{(hallucination_survey2)huang2025survey,(hallucination_survey1)ji2023survey}: it concerns the existence of a fact used by the LLM within the graph, not the correctness of the final answer.
}
In practice, we find that even on questions ToG answers correctly, 16.0\% of the triples asserted in its reasoning traces do not exist in the KG, and a triple-walking method trained with graph-path rewards still shows a hallucination rate of 10.0\% (\autoref{tab:hallucination_table}).
This is not a failure of a particular model, but a consequence of letting a generative model produce free-form answers over serialized context.
Second, the approach is expensive by design.
Each hop in a multi-hop question requires its own round of LLM calls --- serializing a neighborhood and selecting an entity to walk next --- so the cost multiplies with the depth of exploration, regardless of the backbone model.
These two costs of unreliable validity and compounding inference cost are inherent to the triple-based interface itself.

An alternative interface exists: have the LLM generate a formal SPARQL query that is executed directly against the KG~\cite{(sparql)harris2013sparql}.
This approach is structurally appealing on both fronts.
A single query captures multi-hop reasoning as a conjunction of triple patterns, eliminating the per-hop cost multiplication. Also, because the answer is produced by executing the query against the KG rather than by the model's own generation, every returned result is by construction a verified fact in the graph: hallucination is zero by design, not merely reduced.
Despite these advantages, SPARQL generation has received less attention than triple-walking in the LLM era, for a practical reason: the interface demands a level of precision that LLMs easily get wrong.
The model must produce exact schema identifiers from a large fixed vocabulary set, write each edge in its correct direction, and handle structural KG conventions such as mediator nodes.
Yet when any of these is wrong, a SPARQL engine typically returns an empty result set~\cite{(sparql)harris2013sparql}, which does not indicate which triple pattern failed, what the correct identifier might be, or whether the fault lies in one line or in how several lines combine.
%
This leaves the LLM with no more than a binary signal of ``results'' vs.\ ``no results'' to act on when repairing its query.

In this paper, we show that given the right context and feedback, LLMs can generate SPARQL queries effectively enough to achieve state-of-the-art results for KGQA.
We propose \textbf{PARSE (Prompt, Annotate, and Repair with Structural Evaluation)}, a three-stage framework that combines the semantic understanding and instruction-following capabilities of LLMs, with a deterministic annotator that checks validity in the KG (see \autoref{fig:tog_vs_ours}).
In the \emph{Prompt stage}, we supply the LLM with the relations around the question's topic entities and with demonstrations from the training set; this context guides the LLM toward relations that exist in the schema rather than recalling them from parametric knowledge alone.
In the \emph{Annotate stage}, a deterministic engine requiring no LLM calls checks each triple pattern of the draft against the KG, given the lines it depends on, and comments on every line that fails: naming the problem and listing alternatives that actually exist in the KG at that position.
In the \emph{Repair stage}, the LLM rewrites the query using this localized feedback.
The loop repeats until the annotator has nothing left to flag or a fixed budget is exhausted.
%
\revision{Whatever query PARSE returns, its answers are the rows that query retrieves from the KG; whether the query captures the question's intent remains the LLM's responsibility.}

\noindent Our contributions are as follows:
\begin{itemize}[leftmargin=15px]
\item We propose PARSE, a SPARQL-based KGQA framework in which the LLM drafts queries given schema-grounded context, and a deterministic annotator provides line-level feedback to guide iterative repair. As answers are obtained by executing the query against the KG, every answer PARSE returns is grounded in the KG by construction.
\item \revision{We evaluate PARSE on five benchmarks based on Freebase and Wikidata. With the same backbone LLMs, PARSE outperforms Think-on-Graph by up to +27.8 Hit@1 (CWQ) while requiring $\times$3.9--6.4 fewer LLM calls and $\times$3.2--10.6 less wall-clock time.}
\item We analyze the contribution of each context component and of the repair loop, characterize which errors the annotator resolves, and show that 7B-scale models fine-tuned for PARSE can outperform Think-on-Graph with a frontier-scale backbone on three of four Freebase benchmarks.

\end{itemize}
\vspace{-7px}
\section{Related Work}
\vspace{-7px}

\begin{table}[!t]
    \centering
    \caption{\revision{KG hallucination rates on the CWQ test set. Following \cite{(eog)yan2026explore}, we parse every (subject, relation, object) triple asserted in a method's answering trace, and report the rate of triples that do not exist in the KG. We also report rates separately from correctly and incorrectly answered subsets. PARSE answers via SPARQL execution, so its answers cannot rest on non-existing relations by construction.}}
    \label{tab:hallucination_table}
    \vspace{5px}
    \resizebox{.7\linewidth}{!}{
    \begin{tabular}{c|c|c|cc}
    \toprule
    \textbf{Method} & All ($\downarrow$) & Correct Answer ($\downarrow$) & Incorrect Answer ($\downarrow$) \\
    \midrule
    ToG & 17.6\% & 16.0\% & 19.7\% \\ 
    EoG & 11.8\% & 10.0\% & 13.8\% \\
    \midrule
    PARSE (ours) & 0.0\% & 0.0\% & 0.0\% \\
    \bottomrule
    \end{tabular}
    }
    \vspace{-10px}
\end{table}

In this section, we review related work along three axes: triple-based KG traversal methods that dominate current KGQA literature, semantic parsing and SPARQL generation approaches whose goal we share, and iterative refinement techniques whose loop structure PARSE adopts.

\textbf{Triple-based KG Traversal.} \ \ A dominant line of work treats the LLM as an agent that interactively explores the knowledge graph by reading and selecting triples at each step.
Think-on-Graph (ToG~\cite{(tog)sun2024think}) is representative of this paradigm: starting from topic entities, the model iteratively expands one-hop neighborhoods, prunes candidate relations, and selects entities to visit next, accumulating a reasoning chain until it can produce an answer.
Subsequent \emph{tuning-free} work extends this framework with deeper reasoning and retrieval-augmented generation~\cite{(tog2)ma2025think, (tog3)wu2025think}, self-correcting planning~\cite{(pog)chen2024plan}, and tool-based navigation in which the LLM repeatedly queries the neighbors of its current entity~\cite{(sog)sun2026search}.
\emph{Tuning-based} methods instead train the LLM for traversal: RoG~\cite{(rog)luo2024reasoning} fine-tunes the model to generate relation paths that guide retrieval, GCR~\cite{(gcr)luo2024graph} and DoG~\cite{(dog)li2025decoding} constrain decoding to reasoning paths that exist in the graph, and EoG~\cite{(eog)yan2026explore} uses reinforcement learning with path-based rewards to encourage more diverse exploration.
Graph retrieval-augmented generation methods more broadly retrieve graph-structured context for the LLM to read before answering~\cite{(graphrag)han2024retrieval}.
While these methods differ in exploration strategy and training regime, they share a common interface: the LLM reads serialized triples as input and decides where to step next. 
As a consequence, inference cost scales with both exploration breadth and reasoning depth, and the model's output remains only softly grounded in the graph, which can lead to mentioning triples that do not exist in the KG. PARSE sidesteps both limitations by replacing triple-based traversal with a single executable query whose results are guaranteed to exist in the KG.

\textbf{Semantic Parsing with SPARQL.} \ \ Prior to LLMs, KGQA was predominantly framed as semantic parsing: mapping a natural-language question to a formal logical form such as a SPARQL query that can be executed against the KG to retrieve the answer~\cite{(semanticparsing)yih2015semantic, (webqsp)yih2016webqsp}. 
These methods typically decomposed the problem into staged pipelines handling entity linking, relation classification, and query construction as separate components~\cite{(rngkbqa)ye2022rng}, with datasets such as GrailQA~\cite{(grailqa)gu2021beyond} designed to stress generalization to schema unseen during training.
With LLMs, several works generate logical forms and then bind them to the KG: KB-BINDER~\cite{(kb-binder)li2023few} drafts logical forms from few-shot demonstrations and grounds their entities and relations afterwards, Pangu~\cite{(pangu)gu2023dont} has the LLM score candidate plans that a symbolic agent enumerates on the KG, and ChatKBQA~\cite{(chatkbqa)luo2024chatkbqa} fine-tunes an LLM to generate logical forms whose entities and relations are then retrieved.
SPARKLE~\cite{(sparkle)lee2025sparkle} trains a sequence-to-sequence model to generate SPARQL directly, using constrained decoding over the KG to suppress inexecutable queries.
RouterKGQA~\cite{(routerkgqa)yuan2026routerkgqa} fine-tunes a small model to predict constrained relation paths that are converted to SPARQL, invoking a general LLM to repair paths that do not exist in the KG.
These approaches either require task-specific training or ground the query in a single step after it is generated. PARSE instead keeps the LLM untrained and grounds its query iteratively, through line-level feedback from the KG.

\textbf{Iterative Refinement with Feedback.} \ \ A growing body of work uses iterative refinement to improve LLM-generated outputs. Self-Refine~\cite{(self-refine)madaan2023self} introduced the pattern of having a single LLM generate, critique, and revise its own output without external grounding.
However, subsequent work has shown that this intrinsic self-correction is unreliable for tasks requiring correctness guarantees: Huang et al. demonstrate that LLMs struggle to self-correct reasoning without external feedback and may even degrade in performance~\cite{huang2024large}, while Kamoi et al. find through a critical survey that self-correction succeeds reliably only when grounded in external signals~\cite{kamoi2024can}. 
In code generation, this insight has motivated approaches that supply deterministic feedback from compilers and test harnesses; for instance, CoCoGen~\cite{(cocogen)bi2024iterative} uses compiler diagnostics and static analysis to iteratively refine LLM-generated code.
For KGQA, Interactive-KBQA~\cite{(interactivekbqa)xiong2024interactive} lets the LLM call KB search and execution tools over multiple turns, and Vossebeld and Wang~\cite{vossebeld2025learning} train a model with reinforcement learning to refine SPARQL queries from execution feedback.
\revision{In both, the LLM must decide what to query and interpret the raw output of the engine itself, and learn to do so via outcome-based training. PARSE instead makes the feedback itself informative: a deterministic annotator checks every triple pattern against the KG and returns line-level diagnostics stating which segment failed, why, and which alternatives exist, enabling reliable repair without task-specific training.}

\vspace{-5px}
\section{Preliminaries}
\vspace{-5px}

We begin our technical discussion by formalizing the KGQA task, the queries PARSE generates, and the sense in which their answers are grounded. We  then discuss specific challenges that make SPARQL generation difficult for LLMs.

\subsection{Problem Formulation} 

A Knowledge Graph (KG) consists of a set of triples $\mathcal{G} = \{(h, r, t)\} \subseteq \mathcal{E} \times \mathcal{R} \times \mathcal{E}$, where $\mathcal{E}$ and $\mathcal{R}$ are the entity and relation sets, and each triple asserts that head entity $h$ relates to tail entity $t$ by relation $r$. 
Given a natural-language question $q$ and a set of topic entities $\mathcal{T} \subset \mathcal{E}$ identified for the question, the task of Knowledge Graph Question Answering (KGQA) is to retrieve the answer set $\mathcal{A} \subset \mathcal{E}$ using the facts in $\mathcal{G}$. 
Following standard practice in the literature~\cite{(tog)sun2024think, (rog)luo2024reasoning, (eog)yan2026explore}, we assume topic entities are provided: that is, entity linking is treated as a solved upstream step.

Throughout this paper, we primarily work with Freebase~\cite{(freebase)bollacker2008freebase}, a large-scale public KG containing approximately 3.1B triples, 50M entities, and 20.9k relation types, served through a local Virtuoso SPARQL endpoint. At this scale, an LLM cannot be expected to have memorized the graph's contents: a practical KGQA system must retrieve facts from the KG at inference time. Our approach retrieves them via SPARQL, whose specific challenges on Freebase we discuss next.

\vspace{-5px}
\subsection{Challenges of SPARQL Query Generation}
\vspace{-5px}

SPARQL is a query language that expresses a question as a conjunction of triple patterns joined through shared variables~\cite{(sparql)harris2013sparql}. Consider the question ``Which universities did Barack Obama's spouse attend?'' Conceptually, this is a two-hop path of first finding the spouse of Barack Obama, then finding the spouse's education. As such, a readable SPARQL query might look like:
\begin{figure}[H]
\centering
\begin{BVerbatim}
SELECT DISTINCT ?x WHERE {
    Barack_Obama   married_to   ?y .
    ?y             attended     ?x .
}
\end{BVerbatim}
\end{figure}

\noindent However, the actual executable Freebase query looks like this:

\begin{figure}[H]
\centering
\begin{BVerbatim}
SELECT DISTINCT ?x WHERE {
    m.02mjmr   people.person.spouse_s   ?cvt .
    ?cvt       people.marriage.spouse   ?y .
    ?y         people.person.education  ?x .
}
\end{BVerbatim}
\end{figure}

This contrast illustrates three challenges (in addition to the entity linking from \texttt{Barack\_Obama} to \texttt{m.02mjmr}) an LLM faces when generating SPARQL on Freebase:
\begin{itemize}[leftmargin=15px]
    \item \textbf{Exact-match relation identifiers.} Relations follow dotted schema paths (e.g., \texttt{people.person.spouse\_s}) that must be reproduced exactly character-by-character: a single mismatched segment renders the query invalid, leading to an empty result. The relation set for Freebase contains over 20,000 relation types, and the LLM has no principled way to produce the correct string verbatim based on the question's surface form alone.
    \item \textbf{Strict relation direction.} Every triple pattern must also specify the correct direction of the relationship. Writing \texttt{(?cvt, people.person.spouse\_s, m.02mjmr)} when the graph stores the edge in the opposite direction also silently returns empty, though the correct direction is often not predictable from the question.
    \item \textbf{Mediator nodes.} Many Freebase relations do not connect entities directly but pass through an intermediate mediator node (also known as a Compound Value Type or CVT node in case of Freebase). In the example above, what appears as a single \texttt{married\_to} hop in natural language must actually traverse through a marriage record (\texttt{?cvt}) first, turning a conceptually two-hop query into a three-hop query instead. The model must infer these structural hops, which is difficult to do unless the model has full knowledge of the KG schema. \revision{Other KGs represent such n-ary facts differently (e.g., statement nodes with qualifiers in Wikidata~\cite{(wikidata)vrandecic2024wikidata}), but pose the same difficulty.}
\end{itemize}

Compounding these difficulties, a SPARQL engine gives little diagnostic information when a well-formed query is wrong. 
Syntax errors are reported, but a query with a wrong identifier, a reversed edge, or a missing mediator hop simply returns the empty set, without indicating which triple pattern is at fault or whether the fault lies in a relation identifier, an edge direction, or a missing hop. 
A model attempting iterative correction from the engine alone thus receives an essentially binary signal --- empty vs.\ non-empty --- that says little about how to correct its mistakes.



\section{PARSE: Prompt, Annotate, and Repair with Structural Evaluation}

\begin{figure*}[!t]
    \centering
    \includegraphics[width=\linewidth]{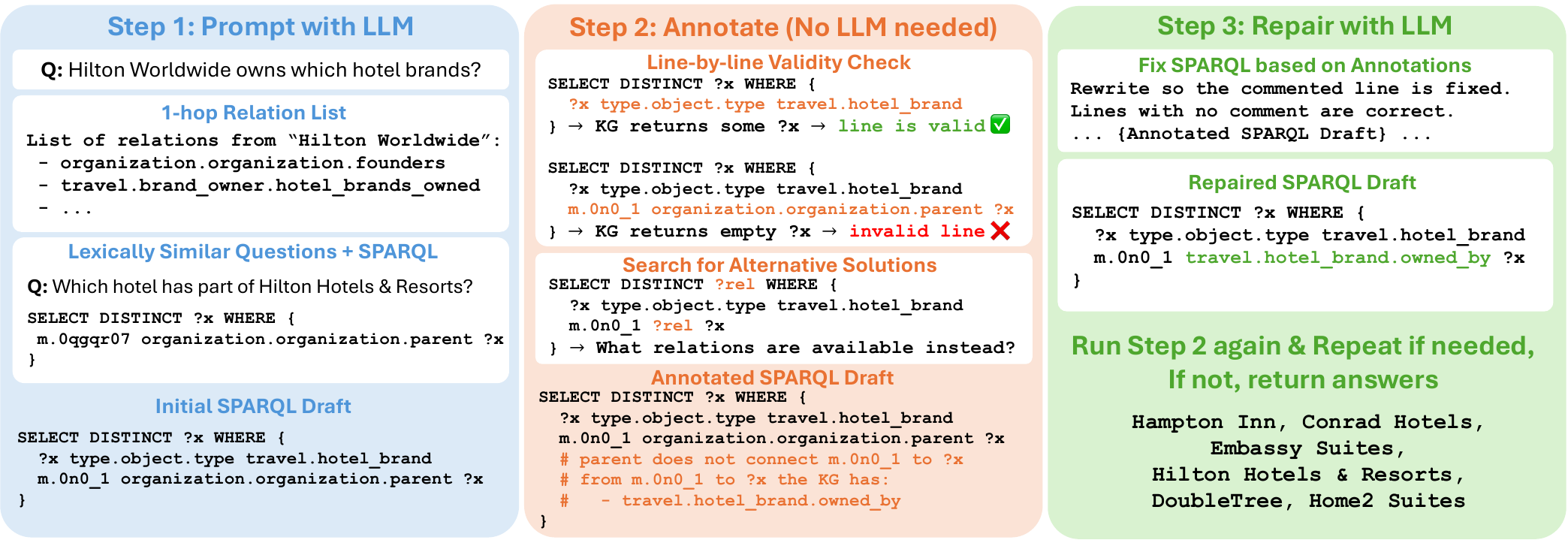}
    \caption{Overview of PARSE. Given a question and its topic entities, the LLM drafts a SPARQL query from the 1-hop relation set and lexically similar demonstrations (Prompt). The annotator checks each triple pattern against the KG, asking which relations actually connect its endpoints in the context of the rest of the query, and comments on failing lines with KG-valid alternatives (Annotate). The LLM rewrites the commented lines (Repair). Annotate and Repair repeat until no line is flagged or the budget is exhausted, and the answers are the results of executing the final query.}
    \label{fig:our_approach}
    \vspace{-15px}
\end{figure*}

Note that the challenges of SPARQL generation for KGQA are \emph{not semantic} --- LLMs can effectively express the meaning of a question as an approximate query --- but \emph{structural}: generating identifiers, edge directions, and patterns that precisely match those in a predefined vocabulary. 
Based on this intuition, PARSE is built on a strict division of labor: the LLM handles the semantics by proposing an initial SPARQL draft that aligns with the question in meaning, while a deterministic annotator verifies strict validity against the KG and suggests alternative solutions when an error is caught. 
The LLM then repairs the draft based on the feedback provided by the annotator. \autoref{fig:our_approach} illustrates the full pipeline, and we discuss each step in detail below.

\subsection{Step 1: Prompt for a SPARQL Query}
\vspace{-3px}

The quality of the initial SPARQL draft directly determines how much work the subsequent repair stages must do: a poor draft may require multiple rounds of correction. Therefore, the first step of PARSE assembles an in-context prompt from two ingredients, each contributing a different kind of grounding.

\textbf{1-Hop Relation Set.} \ \ For each topic entity, we query the KG for all relations attached to the entity, in either direction, and present them as a list grouped by domain and type. For example, given the entity \texttt{Hilton Worldwide}, the model sees relations such as \texttt{business.consumer\_company.brands}. This gives the LLM a concrete vocabulary of valid identifiers to draw from when constructing the query, rather than requiring it to produce exact relations from memory.

\textbf{Lexically Similar Demonstrations.} \ \ In addition to the relation set, we retrieve three question-query pairs from the training data using BM25 similarity over the question text. These few-shot examples provide structural guidance on how to handle mediator nodes and which domains of the KG are relevant. They serve as templates for the shape of the query, complementing the relation set that supplies the identifiers to fill that shape.

Given the question, the 1-hop relation set, and the retrieved demonstrations, the LLM generates a single SPARQL query as its initial draft. We find that this prompt alone already yields an error-free query for a substantial portion of questions (\S\ref{sec:error_analysis}). However, for questions requiring complex multi-hop structures or involving schema patterns not well represented in the demonstrations, the draft tends to contain incorrect relation identifiers or malformed structural patterns, which the subsequent Annotate and Repair stages are designed to detect and correct.

\algrenewcommand\algorithmicrequire{\textbf{Input:}}
\algrenewcommand\algorithmicensure{\textbf{Output:}}

\begin{algorithm}[t]
\caption{\textsc{Annotate}$(Q, \mathcal{G})$}
\label{alg:annotate}
\begin{algorithmic}[1]
\Require Draft query $Q$; KG $\mathcal{G}$
\Ensure Comments $C$ attached to lines of $Q$
\State $\Gamma \gets$ groundings from $Q$ \Comment{topic entities, typed variables, labeled variables}
\State $S \gets \emptyset$; \ $C \gets \emptyset$ \Comment{set of accepted patterns and comments}
\For{each triple pattern $\ell = (s, r, o)$ of $Q$ in dependency order from $\Gamma$}
    \State $P^{\rightarrow} \gets \textsc{Run}\big(\texttt{SELECT ?p WHERE } \{\, \Gamma_\ell \cup S_\ell \cup \{(s, \texttt{?p}, o)\} \,\}\big)$\Comment{$\Gamma_\ell, S_\ell$:  context up to $\ell$}
    \If{$r \in P^{\rightarrow}$}
        \State $S \gets S \cup \{\ell\}$ \Comment{accept triple $\ell$}
    \Else
        \State $C \gets C \cup \textsc{Diagnose}(\ell, P^{\rightarrow}, \Gamma, S, \mathcal{G})$ \Comment{reject: flag triple $\ell$}
    \EndIf
\EndFor
\If{$C = \emptyset$}
    \State \Return \textsc{QueryLevelCheck}$(Q, \mathcal{G})$ \Comment{if no flags, check query-level filters/modifiers}
\EndIf
\State \Return $C$
\end{algorithmic}
\end{algorithm}

\subsection{Step 2: Annotate the SPARQL Draft}\label{sec:method_annotate}
\vspace{-4px}

Once the LLM produces a draft, it is passed to the annotator: a deterministic procedure that requires no LLM calls (Alg.~\ref{alg:annotate}). The annotator reads the draft line by line, separating triple patterns from type constraints, label constraints, and filters.

\revision{\textbf{Line-Level Checks.} \ \ The annotator first collects the query's \emph{groundings}: entities named in the query (including the topic entities), variables constrained by a type line, and variables anchored by a label. 
It then visits the triple patterns in order of dependency, starting from patterns attached to a grounding and expanding outward, so that each pattern is checked after the part of the query it connects to. 
For a pattern $(s, r, o)$, the annotator issues a single SPARQL query asking which relations connect $s$ and $o$, given the groundings and the previously accepted patterns in the same connected part of the query (Alg.~\ref{alg:annotate}, line~6); all joins are evaluated by the SPARQL engine. 
If $r$ is among the returned relations, the pattern is accepted and constrains the patterns checked after it. 
Otherwise, it is flagged and left out of the accepted set, and the walk continues. 
The annotator thus flags every failing pattern in a single pass, so a draft with several independent errors can be repaired in one round.}


\revision{\textbf{Diagnosing Failures.} \ \ Each flagged pattern receives an inline comment stating why it failed and what the KG offers instead (Alg.~\ref{alg:candidates}; message templates in Appendix):
\begin{itemize}[leftmargin=15px]
    \item \emph{A non-existing relation:} $r$ is not a relation of the KG. Any query containing this pattern returns no results, so the line itself must change; the comment lists relations that do connect $s$ and $o$ in the current context.
    \item \emph{A relation that does not connect:} $r$ exists, but does not connect $s$ and $o$ under the generated pattern. A comment lists up to five relations that do, and separately up to three that connect them in the reverse direction, so a reversed edge can be told apart from a wrong identifier.
    \item \emph{A conflict with other lines:} if no relation connects $s$ and $o$ in either direction, the annotator checks the entity endpoint of the pattern on its own. If $r$ is a relation of that entity, the pattern is plausible in isolation but ruled out by constraints elsewhere in the query, and the comment directs the LLM to revise those lines instead. 
\end{itemize}
Candidates are ranked by Jaccard similarity to the failed relation, treating the segments of dotted identifiers as tokens. In addition, patterns that lose their connection to every grounding once a failing line is set aside are checked against the declared domain and range of their relation, type lines naming a nonexistent class are flagged, and each comment lists relations already rejected for the same position in earlier rounds.}


\revision{\textbf{Query-Level Checks.} \ \ If no line is flagged, the annotator executes the full query. If it returns no results, the annotator removes the \texttt{FILTER}s, \texttt{ORDER BY}, and \texttt{LIMIT} in turn and re-executes, reporting which construct eliminates every answer, or that the patterns are valid individually but unsatisfiable jointly. Queries with constructs outside the supported fragment (\texttt{UNION}, \texttt{OPTIONAL}, \texttt{MINUS}, nested \texttt{SELECT}) receive only this query-level check.}

\begin{algorithm}[t]
\caption{\textsc{Diagnose}$(\ell, P^{\rightarrow}, \Gamma, S, \mathcal{G})$}
\label{alg:candidates}
\begin{algorithmic}[1]
\Require Failed triple $\ell = (s, r, o)$; relations $P^{\rightarrow}$ from $s$ to $o$; context $\Gamma$; accepted triples $S$; KG $\mathcal{G}$
\Ensure A comment for line $\ell$
\State $\textsc{Top}_k(X) \gets$ retrieves $k$ relations from $X$ that are most similar to $r$ in Jaccard similarity
\If{$r \notin \mathcal{R}$} \Comment{if relation does not exist in KG}
    \State \Return ``no property $r$'' $+\ \textsc{Top}_5(P)$
\EndIf
\State $P^{\leftarrow} \gets \textsc{Run}\big(\texttt{SELECT ?p WHERE } \{\, \Gamma_\ell \cup S_\ell \cup \{(o, \texttt{?p}, s)\} \,\}\big)$ \Comment{check reverse direction}
\If{$P^{\rightarrow} \cup P^{\leftarrow} \neq \emptyset$} \Comment{relation exists in KG, but does not connect $s$ and $o$}
    \State \Return ``nothing connects $s$ and $o$ by $r$'' $+\ \textsc{Top}_5(P^{\rightarrow})\ +\ \textsc{Top}_3(P^{\leftarrow})$
\EndIf
\State $a \gets$ the grounded endpoint of $\ell$ \State $R_a \gets$ relations attached to $a$ in either direction
\If{$r \in R_a$} \Comment{triple is in conflict with other lines}
    \State \Return ``$r$ is a real property of $a$, ruled out by other constraints: fix those lines''
\EndIf
\State \Return ``no property joins them as written''
\end{algorithmic}
\end{algorithm}


\revision{\textbf{What the Annotator Establishes.} \ \ A pattern flagged as a non-existing relation must change for the query to return any result, and an accepted pattern's relation connects its endpoints in the KG given the patterns it depends on. The line at which a failure is reported is where the query fails, which need not be where the error was made: an earlier pattern may connect, but to the wrong entities. The conflict diagnosis addresses the most direct form of this case, and the repair step may revise any line. When the annotator flags nothing, the full query returns a non-empty result.}

\subsection{Step 3: Repair for KG-grounded Validity}


\revision{
If the annotator flags any line, the LLM receives the question, the 1-hop relation set, and the draft with its inline comments, together with the relations reachable from the query's intermediate nodes. 
It is instructed to fix every commented line while keeping the uncommented lines, which have been verified against the KG, and the overall shape of the query, unless a comment indicates that the shape itself is wrong. 
The repaired query is passed back to the annotator, and the loop repeats until the annotator flags nothing or a budget of ten LLM calls (the draft and up to nine repairs) is exhausted; in the last case, the round with the fewest annotations is kept. 
In practice, we find the budget is rarely approached: PARSE uses less than 2 LLM calls per question on average with frontier models (Section~\ref{sec:efficiency}).
}


Note that PARSE's termination criterion is deliberately asymmetric: the annotator can certify that a query has no detectable structural violations, but does not certify that it returns the correct answer. This design reflects the division of labor within PARSE: the annotator is responsible for structural validity and structural validity only --- ensuring that every identifier exists, every edge direction is correct, and every pattern has valid bindings. Whether the resulting query precisely captures the \emph{semantic intent} of the question is entirely the LLM's responsibility.
\vspace{-7px}
\section{Experimental Results}
\vspace{-3px}

Having described our framework PARSE, we now evaluate it empirically. Our experiments are organized around five research questions:
\begin{itemize}[leftmargin=15px]
    \item \textbf{RQ1:} How well does SPARQL generation with structural feedback perform in accuracy?
    \item \textbf{RQ2:} Does the SPARQL-based design yield gains in efficiency compared to KG-triple traversal?
    \item \textbf{RQ3:} How do individual components of the initial prompt contribute to SPARQL quality?
    \item \textbf{RQ4:} What errors does the annotator resolve, and what errors remain after repair?
    \item \textbf{RQ5:} Can fine-tuning smaller models to run PARSE close the gap with frontier-scale models?
\end{itemize}

\begin{table*}[!t]
\centering
\caption{\revision{KGQA accuracy in Hit@1 and F1 scores on four Freebase benchmarks and QALD-10 over Wikidata. Rows marked $\dagger$ are reported from the respective papers, with their own backbones and setups; ToG and PARSE rows with Claude backbones are from our runs under identical conditions. Best performance within each column is marked in \textbf{bold}.}}
\label{tab:final_results_table}
\resizebox{\linewidth}{!}{
\begin{tabular}{lr|cccccccc|cc}
\toprule
\multirow{2}{*}{\textbf{Method}} & \multirow{2}{*}{\textbf{Model}} & \multicolumn{2}{c}{\textbf{CWQ}} & \multicolumn{2}{c}{\textbf{GrailQA}} & \multicolumn{2}{c}{\textbf{WebQSP}} & \multicolumn{2}{c|}{\textbf{WebQuestions}} & \multicolumn{2}{c}{\textbf{QALD-10}} \\
& & Hit@1 & F1 & Hit@1 & F1 & Hit@1 & F1 & Hit@1 & F1 & Hit@1 & F1 \\
\midrule
\multicolumn{12}{c}{\textit{Tuning-based}} \\
\midrule
RoG$^\dagger$~\cite{(rog)luo2024reasoning} & Llama2-7B & 62.6 & 56.2 & - & - & 85.7 & 70.8 & - & - & - & - \\
\cmidrule{2-12}
\multirow{2}{*}{DoG$^\dagger$~\cite{(dog)li2025decoding}} & Qwen2.5-7B & 74.1 & - & - & - & 92.7 & - & - & - & - & - \\ 
& Llama3.1-8B & 76.2 & - & - & - & 91.4 & - & - & - & - & - \\
\cmidrule{2-12}
GCR$^\dagger$~\cite{(gcr)luo2024graph} & Llama3.1-8B & 75.8 & 61.7 & - & - & 92.2 & 79.1 & - & - & - & - \\
\cmidrule{2-12}
\multirow{2}{*}{EoG$^\dagger$~\cite{(eog)yan2026explore}} & Qwen2.5-7B & 82.7 & 73.8 & 91.7 & 88.5 & 90.7 & 78.1 & - & - & - & - \\
& Llama3.1-8B & 86.6 & 77.9 & 92.1 & 90.6 & \bf 92.8 & 81.3 & - & - & - & - \\
\cmidrule{2-12}
EVER$^\dagger$~\cite{(ever)zhang2026execution} & Llama2-13B & 84.9 & 81.2 & - & - & 86.9 & 81.8 & - & - & - & - \\
\cmidrule{2-12}
\multirow{2}{*}{RouterKGQA$^\dagger$~\cite{(routerkgqa)yuan2026routerkgqa}} & Llama3.1-8B & \multirow{2}{*}{89.7} & \multirow{2}{*}{\bf 83.8} & \multirow{2}{*}{-} & \multirow{2}{*}{-} & \multirow{2}{*}{91.2} & \multirow{2}{*}{\bf 86.4} & \multirow{2}{*}{-} & \multirow{2}{*}{-} & \multirow{2}{*}{-} & \multirow{2}{*}{-} \\ 
& + GPT-4o-mini & & & & & & & & \\
\midrule
\multicolumn{12}{c}{\textit{Tuning-free}} \\
\midrule
SoG$^\dagger$~\cite{(sog)sun2026search} & GPT-4o & 75.1 & - & 86.9 & - & 91.3 & - & - & - & 74.4 & - \\
\cmidrule{2-12}
\multirow{4.5}{*}{ToG~\cite{(tog)sun2024think}} & GPT-4$^\dagger$ & 67.6 & - & 81.4 & - & 82.6 & - & 57.9 & - & - & - \\ 
& Haiku-4.5 & 49.7 & 31.3 & 79.0 & 62.2 & 80.7 & 51.7 & 62.9 & 41.0 & 64.7 & 60.5 \\
& Sonnet-5 & 58.5 & 53.2 & 81.2 & 68.7 & 85.5 & 63.8 & 67.6 & 52.4 & 66.3 & 62.6 \\
& Opus-5 & 63.4 & 59.8 & 83.4 & 70.5 & 87.4 & 65.6 & 68.3 & 53.9 & 69.4 & 65.0 \\
\cmidrule{1-12}
\multirowcell{3}{PARSE\\(ours)} & Haiku-4.5 & 79.6 & 71.3 & 87.6 & 85.1 & 85.8 & 77.9 & 66.9 & 50.0 & 83.5 & 79.6 \\
& Sonnet-5 & 87.5 & 79.5 & 91.6 & 89.3 & 88.2 & 81.7 & 69.2 & 52.4 & 87.0 & \bf 82.9 \\
& Opus-5 & \bf 91.2 & \bf 83.8 & \bf 93.3 & \bf 91.5 & 90.7 & 84.8 & \bf 71.5 & \bf 54.6 & \bf 87.7 & 82.1 \\
\bottomrule
\end{tabular}
}
\vspace{-12px}
\end{table*}

\vspace{-3px}
\subsection{Quantitative Accuracy Results (RQ1)}
\vspace{-3px}

\textbf{Setup.} \ \ We run PARSE with three closed-source frontier models: Haiku-4.5, Sonnet-5, and Opus-5. 
All models are queried under the API's default sampling settings. 
To measure run-to-run variance, we repeat each PARSE configuration three times. 
As our primary baseline, we reproduce Think-on-Graph (ToG~\cite{(tog)sun2024think}) with the same three models, enabling a comparison in which the backbone LLM, the KG endpoint, and the test questions are all identical. 
We additionally report published results of recent KGQA methods, both tuning-free (SoG~\cite{(sog)sun2026search}) and tuning-based, covering triple-walking (RoG~\cite{(rog)luo2024reasoning}, DoG~\cite{(dog)li2025decoding}, GCR~\cite{(gcr)luo2024graph}, EoG~\cite{(eog)yan2026explore}) and semantic parsing (EVER~\cite{(ever)zhang2026execution}, RouterKGQA~\cite{(routerkgqa)yuan2026routerkgqa}).
%

We evaluate on four established KGQA benchmarks over Freebase~\cite{(freebase)bollacker2008freebase}, chosen to cover a range of reasoning complexity and generalization demands. 
CWQ~\cite{(cwq)talmor2018web} contains multi-hop, multi-constraint questions requiring compositional reasoning over 2--4 hops, making it the most challenging test of PARSE's ability to generate complex join structures. 
GrailQA~\cite{(grailqa)gu2021beyond} is designed to stress schema generalization, with i.i.d., compositional, and zero-shot splits: the zero-shot split requires relations that are not covered in the training set. 
WebQSP~\cite{(webqsp)yih2016webqsp} and WebQuestions~\cite{(webquestions)berant2013semantic} focus on simpler 1--2 hop questions, serving as controlled settings where first-draft accuracy is expected to be high. 
\revision{To test whether PARSE transfers beyond Freebase, we further evaluate on QALD-10~\cite{(qald)usbeck2024qald} that operates on the Wikidata KG~\cite{(wikidata)vrandecic2024wikidata}, whose schema differs substantially from Freebase.}
%
We report Hit@1 and F1 following prior work. 
Dataset statistics are shared in Appendix~\ref{sec:app_dataset_statistics}.

\textbf{Results.} \ \ \autoref{tab:final_results_table} presents the full accuracy comparison. 
Under a controlled comparison using the same backbone LLM, PARSE consistently and substantially outperforms ToG across all benchmarks. 
With Opus-5, PARSE achieves 91.2 Hit@1 and 83.8 F1 on CWQ, compared to ToG's 63.4 and 59.8 --- an improvement of +27.8 Hit@1 and +24.0 F1.
The gains extend across benchmarks: PARSE reaches 21.0 higher F1 on GrailQA and 19.2 higher on WebQSP. 
These improvements are largest on benchmarks requiring multi-hop compositional reasoning (\textit{i.e.}, CWQ), where the structural advantages of single-query generation over iterative triple traversal are most pronounced. 
Notably, PARSE with Haiku-4.5 --- the smallest and cheapest model in the Claude family --- achieves 79.6 Hit@1 on CWQ, surpassing ToG with the much larger Opus-5 (63.4) by a wide margin.
\revision{The same pattern holds on Wikidata as on QALD-10, PARSE with Opus-5 improves over ToG by +18.3 Hit@1 and +17.1 F1, and even PARSE with Haiku-4.5 (83.5 Hit@1) surpasses ToG with Opus-5 (69.4).}

\revision{Against published results, PARSE with Opus-5 achieves best performance among all methods on CWQ, GrailQA, and WebQuestions despite requiring no task-specific training. 
%
%
For example, it outperforms the RL-tuned EoG with Llama3.1-8B on CWQ (91.2 vs.\ 86.6 Hit@1) and GrailQA (93.3 vs.\ 92.1), and the tuning-free SoG with GPT-4o on both (91.2 vs.\ 75.1 and 93.3 vs.\ 86.9). 
On WebQSP, which mostly contains short 1-or-2 hop questions, several methods lead PARSE: EoG (92.8 vs.\ 90.7 Hit@1), SoG (91.3), and RouterKGQA (91.2 Hit@1, 86.4 vs.\ 84.8 F1).
This suggests that the advantage of a single repaired query is largest on long, compositional reasoning chains, but when the task requires shorter paths, methods trained on in-distribution patterns can match or exceed it.
}

\vspace{-5px}
\subsection{Efficiency Comparison (RQ2)}\label{sec:efficiency}
\vspace{-4px}

\textbf{Setup.} \ \ A central motivation for PARSE is that SPARQL generation should be inherently more efficient than iterative KG triple-walking: a single query captures multi-hop reasoning in one generation pass, whereas ToG requires at least two LLM calls per hop (one to prune relations, another to select entities). To verify this, we measure three efficiency metrics averaged across all test questions of the four Freebase benchmarks: number of LLM calls, output token count, and wall-clock time. We compare PARSE against ToG using the same Claude backbone across three tiers (Haiku-4.5, Sonnet-5, Opus-5), ensuring that any efficiency difference reflects the method rather than the model.

\begin{wraptable}{r}{7cm}
\centering
\hfill
\centering
\vspace{-2px}
\resizebox{\linewidth}{!}{
\begin{tabular}{cc|cccc}
\toprule
\multirow{2}{*}{\textbf{Model}} & \multirow{2}{*}{\textbf{Method}} & LLM & Input & Output & Time  \\
& & Calls & Tokens & Tokens & (seconds) \\
\midrule
\multirow{3.5}{*}{Haiku-4.5} & ToG & 7.5 & 9,777 & 1,587 & 18.8 \\
& PARSE & 1.9 & 3,276 & 219 & 3.7 \\
\cmidrule{2-6}
& Reduction & $\times$3.9 & $\times$3.0 & $\times$7.2 & $\times$5.1 \\
\midrule
\multirow{3.5}{*}{Sonnet-5} & ToG & 7.9 & 13,874 & 2,502 & 36.2 \\
& PARSE & 1.5 & 3,381 & 812 & 11.3 \\
\cmidrule{2-6}
& Reduction & $\times$5.4 & $\times$4.1 & $\times$3.1 & $\times$3.2 \\
\midrule
\multirow{3.5}{*}{Opus-5} & ToG & 7.1 & 11,973 & 2,759 & 42.4 \\
& PARSE & 1.3 & 3,052 & 506 & 7.5 \\
\cmidrule{2-6}
& Reduction & $\times$5.4 & $\times$3.9 & $\times$5.4 & $\times$5.6 \\
\bottomrule
\end{tabular}
}
\caption{Inference cost per question averaged over four Freebase benchmarks. We compare PARSE vs. ToG, both served through the same API-calling framework for fair comparison. PARSE shows significant reductions in both LLM-cost and latency.}
\label{tab:latency_table}
\vspace{-15px}
\end{wraptable}
\textbf{Results.} \ \ \autoref{tab:latency_table} confirms that PARSE is substantially more efficient across all configurations. With Opus-5, PARSE requires 1.3 LLM calls per question compared to ToG's 7.1 --- a $\times$5.4 reduction. Token usage also drops by $\times$3.9 and $\times$5.4 for input and output, respectively, and wall-clock time also from 42.4 seconds to 7.5 seconds ($\times$5.6 reduction). The efficiency advantage holds across all model tiers: Haiku-4.5 sees $\times$3.9 fewer calls and $\times$5.1 less time, while Sonnet-5 achieves $\times$5.4 fewer calls and $\times$3.2 less time. The slightly lower output token reduction for Sonnet-5 ($\times$3.1 vs.\ Opus-5's $\times$5.4) reflects its more verbose generation style, but the call count remains reduced significantly across all configurations.

The source of these gains is straightforward: PARSE generates the full multi-hop query in a single LLM call regardless of reasoning depth, and the repair loop fires only when the first draft contains structural errors. 
The annotator's verification is essentially free --- lightweight SPARQL queries against a local endpoint with millisecond-scale latency. 
In contrast, ToG must invoke the LLM at every hop even when the reasoning path is unambiguous, because the model can only see one neighborhood at a time and has no mechanism to express the full path at once.

\begin{table}[!t]
    \centering
    \caption{Ablation of the KG-context in the prompt (1-hop relations and demonstrations) and of the repair loop, using Opus-5. Accuracy columns report F1; efficiency columns are per-question means over all four Freebase benchmarks. With the repair loop, KG-context reduces LLM calls and latency at the cost of higher input token usage.}
    \label{tab:agentic_ablation_table_with_efficiency}
    \vspace{2px}
    \resizebox{\linewidth}{!}{
    \begin{tabular}{cc|ccc|cccc|cccc}
    \toprule
    \textbf{KG-Context} & \textbf{Repair} & \multirow{2}{*}{\textbf{CWQ}} & \multirow{2}{*}{\textbf{WebQSP}} & \multirow{2}{*}{\textbf{WebQuestions}} & \multicolumn{4}{c|}{\textbf{GrailQA}} & \multicolumn{4}{c}{\textbf{Efficiency (averaged over all datasets)}}\\
    \textbf{in Prompt} & \textbf{Loop} &  &  &  & Overall & I.I.D. & Compositional & Zero-shot & LLM Calls & In Tokens & Out Tokens & Time (s)\\
    \midrule
    \xmark & \xmark & 54.0  & 74.9  & 47.7  & 31.5 & 37.7 & 44.6 & 24.3 & 1.0 & 896 & 414 & 6.1\\
    \cmark & \xmark & 77.2 & 82.8 & 52.0 & 76.0 & 72.1 & 73.3 & 78.6 & 1.0 & 2,374 & 258 & 4.1\\
    \xmark & \cmark & 76.0 & 79.9 & 51.2 & 84.1 & 83.2 & 76.3 & 87.3 & 1.6 & 1,519 & 868 & 12.3\\
    \midrule
    \cmark & \cmark & 83.8 & 84.8 & 54.6 & 91.5 & 96.3 & 82.5 & 92.5 & 1.3 & 3,052 & 506 & 7.5\\
    \bottomrule
    \end{tabular}
    }
    \vspace{-10px}
\end{table}
\begin{figure}[t]
  \centering
  \begin{subfigure}[b]{0.32\textwidth}
      \centering
      \includegraphics[width=\textwidth]{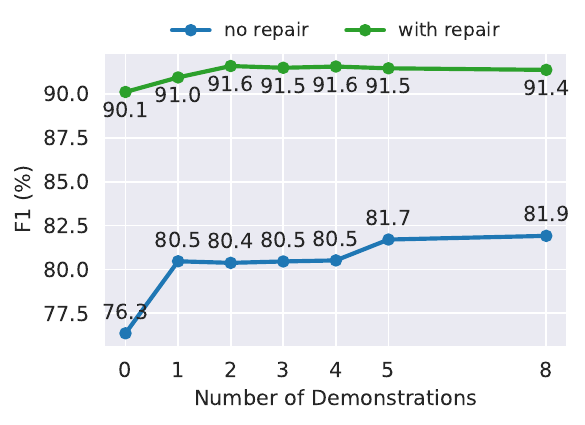}
      \label{fig:ablation_num_demos}
  \end{subfigure}
  \hfill
  \begin{subfigure}[b]{0.32\textwidth}
      \centering
      \includegraphics[width=\textwidth]{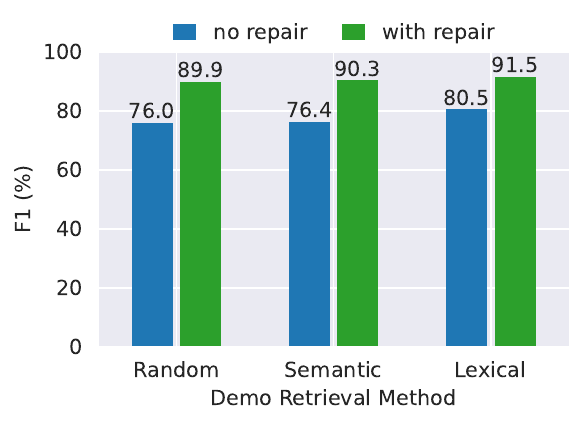}
      \label{fig:ablation_demo_ret}
  \end{subfigure}
  \hfill
  \begin{subfigure}[b]{0.32\textwidth}
      \centering
      \includegraphics[width=\textwidth]{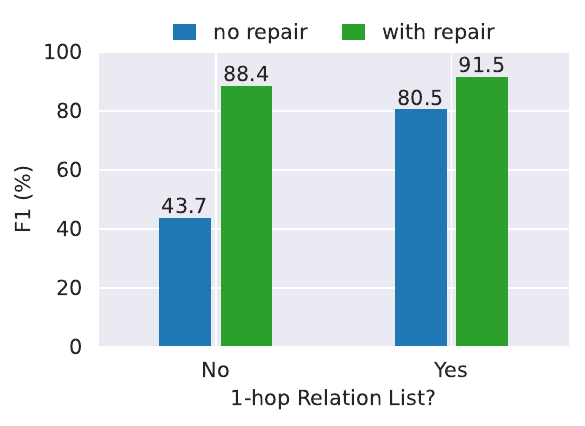}
      \label{fig:ablation_prop_list}
  \end{subfigure}
  \vspace{-17px}
  \caption{Ablation on the context given during the initial prompting step of PARSE in GrailQA. All plots indicate F1 scores on the y-axis. (Left) Varying the number of demonstrations in the prompt. (Middle) Varying the method used for retrieving demonstrations from the training set. (Right) Prompting with or without the list of 1-hop relations connected to the topic entity. Our default setup uses 3 demonstrations, lexical demo retrieval, and also 1-hop relation lists.}
  \label{fig:context_ablation_studies}
  \vspace{-12px}
  \end{figure}

\vspace{-7px}
\subsection{Ablation Studies (RQ3)}
\vspace{-7px}

\textbf{Setup.} \ \ We isolate the contribution of PARSE's core components through a series of ablations using Opus-5. 
First, we conduct a 2-by-2 ablation that measures performance after removing (1) the additional context provided during the initial drafting step (1-hop relation set and few-shot demonstrations), (2) the repair loop that follows if an error is detected by the annotator, or (3) both. 
Furthermore, we examine three design choices within the prompt stage: the number of retrieved demonstrations (ranging from 0 to 8), the retrieval strategy (random, semantic, or lexical), and the presence or absence of the 1-hop relation set. 
For semantic retrieval, we measure the cosine-similarity of embeddings obtained by passing the question text through a 110M-parameter Sentence Transformer\footnote{We use the model available in \url{https://huggingface.co/sentence-transformers/all-mpnet-base-v2}.}. 
The context ablations are evaluated on GrailQA using F1, with each condition tested both with and without the repair loop to reveal interaction effects.

\textbf{Results.} \ \ \autoref{tab:agentic_ablation_table_with_efficiency} shows that both components contribute substantially and complementarily.
From a baseline with no context and no repair, adding the repair loop alone improves CWQ by +22.0 and GrailQA by +52.6; adding context alone improves CWQ by +23.2 and GrailQA by +44.5. 
The full configuration of PARSE with both enabled achieves 83.8 on CWQ and 91.5 on GrailQA, exceeding either component in isolation. 
The repair loop provides the largest gains on GrailQA's zero-shot split (+63.0), where the model encounters schema absent from the demonstration set and must be guided through the annotator's feedback.

\autoref{fig:context_ablation_studies} reveals that the repair loop acts as a robustness mechanism across prompt design choices. 
Increasing the number of demonstrations from 1 to 8 marginally increases performance without repair (+1.4 F1), while with repair it remains stable around 91.0 regardless of count --- even a single demonstration suffices.
Comparing retrieval strategies, lexical retrieval with BM25 (our default) outperforms random choice by approximately 4.5 F1 on initial drafts before repair, but when repair loops are involved, the gap narrows to 1.6 F1, as the annotator largely compensates for weaker guidance from the demonstrations. 
The 1-hop relation set is shown to be the single most impactful context component for draft quality: without repair, it improves F1 by +36.8 points, while with repair enabled, the gap shrinks to +3.1 points. This shows that the annotator is capable of recovering erroneous SPARQL drafts led by missing context.

\begin{figure}[t]
  \centering
  \includegraphics[trim={0 0 0 225px},clip,width=.5\textwidth]{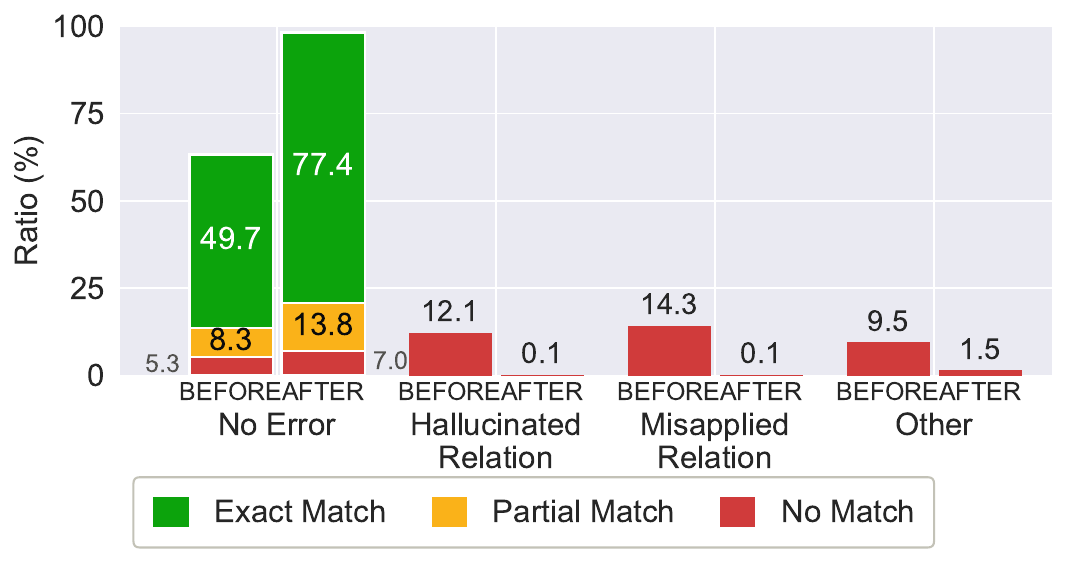}\\
  \vspace{-4px}
  \begin{subfigure}[b]{0.48\textwidth}
      \centering
      \includegraphics[trim={0 45px 0 0},clip,width=\textwidth]{figures/v1a_error_cases_sbs_cwq.pdf}
      \vspace{-10px}
      \caption{CWQ}
      \label{fig:error_cwq}
  \end{subfigure}
  \hfill
  \begin{subfigure}[b]{0.48\textwidth}
      \centering
      \includegraphics[trim={0 45px 0 0},clip,width=\textwidth]{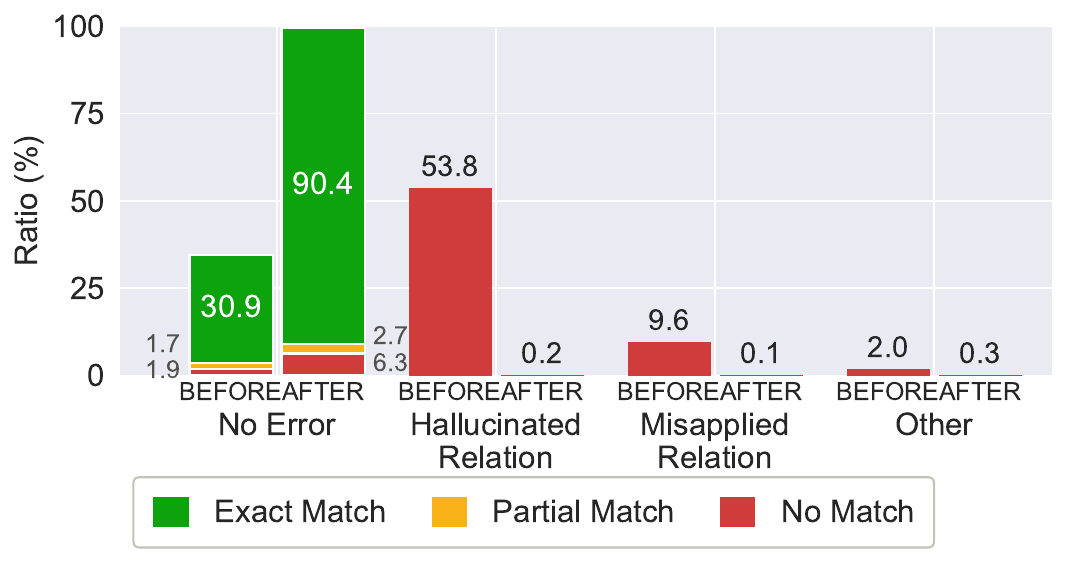}
      \vspace{-10px}
      \caption{GrailQA}
      \label{fig:error_grailqa}
  \end{subfigure}\\
  \vspace{-2px}
  \begin{subfigure}[b]{0.48\textwidth}
      \centering
      \includegraphics[trim={0 45px 0 0},clip,width=\textwidth]{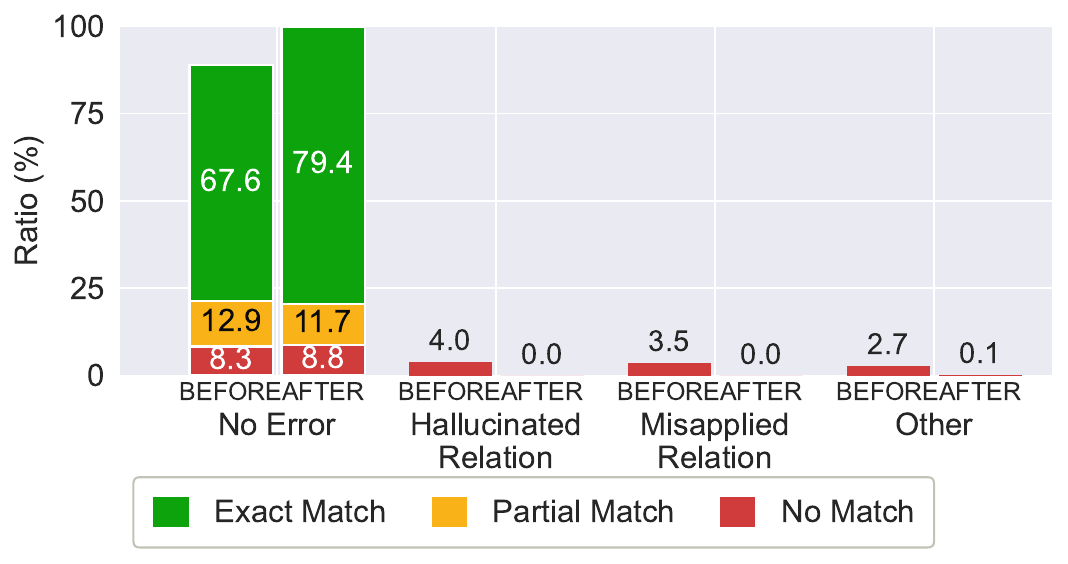}
      \vspace{-10px}
      \caption{WebQSP}
      \label{fig:error_webqsp}
  \end{subfigure}
  \hfill
  \begin{subfigure}[b]{0.48\textwidth}
      \centering
      \includegraphics[trim={0 45px 0 0},clip,width=\textwidth]{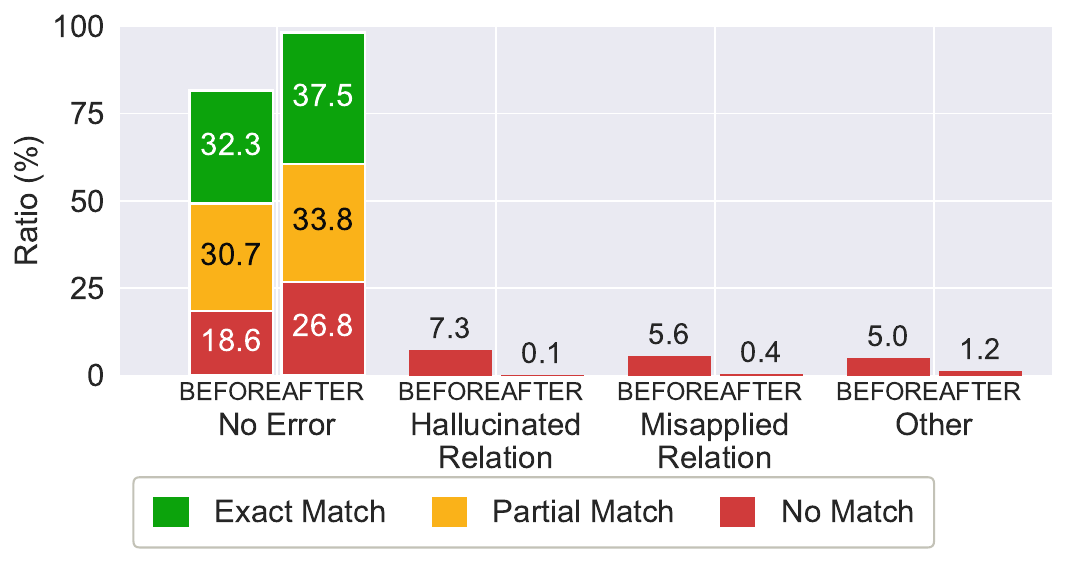}
      \vspace{-10px}
      \caption{WebQuestions}
      \label{fig:error_webquestions}
  \end{subfigure}
  \caption{Breakdown of SPARQL errors before and after the repair loop in PARSE. \textsc{Hallucinated Relation} indicates the percentage of queries that include a relation that does not exist anywhere in the KG. \textsc{Misapplied Relation} indicates that all relations are valid in the KG but are used incorrectly (\textit{e.g.,} incorrect edge direction). \textsc{Other} captures other remaining errors such as broken joins. The colors indicate correctness: \textcolor{CORRECT}{exact match}, \textcolor{PARTIAL}{partial match}, or \textcolor{WRONG}{no overlap} with the gold answer set. After repair, structural errors such as hallucinated and misapplied relations are nearly eliminated.}
  \label{fig:error_cases}
  \vspace{-10px}
  \end{figure}

\subsection{Error Analysis (RQ4)}\label{sec:error_analysis}
\vspace{-5px}

\textbf{Setup.} \ \ To understand what the repair loop fixes and where residual errors concentrate, we categorize every SPARQL query produced by PARSE (with Opus-5) into one of four outcomes: (1) \textit{No error} --- the query executes and returns a non-empty set of answers from the KG; (2) \textit{Hallucinated relation} --- the query uses a relation identifier that does not exist anywhere in the KG; (3) \textit{Misapplied relation} --- the query uses a relation that exists in the KG but is invalid for the specific entity or direction in question; and (4) \textit{Other} --- remaining errors such as broken joins. 
We perform this categorization at two stages: on the initial draft before any repair vs. on the final query after the full PARSE pipeline, allowing us to directly measure what the repair loop resolves and what remains a challenge for PARSE. 
Within each outcome, we further split queries by whether their answers exactly match, partially match, or do not overlap with the gold answer set.
Refer to \autoref{fig:qualitative} in \autoref{sec:append_examples} for qualitative examples demonstrating these errors and how the annotations can help repair those mistakes.

\textbf{Results.} \ \ \autoref{fig:error_cases} presents the error breakdown across all four Freebase benchmarks. Before repair, structural errors account for a substantial portion of failures: on CWQ, hallucinated and misapplied relations together constitute 52.5\% of incorrect results; on GrailQA, hallucinated relations alone account for over 77.9\% of incorrect results, reflecting the difficulty of generating correct identifiers for schema unseen in demonstrations. After repair, these structural errors are nearly eliminated across all benchmarks, dropping to below 0.5\% of all queries across all datasets. This confirms that the annotator's incremental checks and alternative relation retrieval mechanism effectively resolve the exact failure modes they are designed to catch.

The residual errors after repair are almost entirely semantic: the query passes every check and returns a non-empty answer set from the KG, but the LLM selected a pattern that deviates from the question's intent. 
\revision{As discussed in Section~\ref{sec:method_annotate}, such errors lie outside the annotator's scope by design: the annotator verifies that a query is structurally valid on the KG, not that it captures what the question asks.}
WebQuestions shows the smallest gain from repair (32.3 to 37.5 no-error rate), with a higher proportion of semantic errors persisting. 
This is consistent with WebQuestions' short and often underspecified questions that can admit multiple valid interpretations --- a challenge that is fundamentally semantic rather than structural, and thus addressable only through better question understanding in the LLM itself.
This validates PARSE's division of labor: the annotator eliminates structural errors towards validity in the KG, and the remaining performance ceiling is determined by the LLM's ability to interpret the question correctly. 




\begin{table}[!t]
    \centering
    \caption{F1 scores before and after fine-tuning with 7B-scale models. Best and second-best scores are in bold or underlined. With fine-tuning, small models can outperform ToG with a frontier-scale LLM on three of four benchmarks.}
    \label{tab:finetuning_results_table}
    \vspace{5px}
    \resizebox{.66\linewidth}{!}{
    \begin{tabular}{r|cccc}
    \toprule
    {\textbf{Model}} & {\textbf{CWQ}} & {\textbf{GrailQA}} & {\textbf{WebQSP}} & {\textbf{WebQuestions}} \\
    \midrule
    PARSE (Opus-5) & \bf 83.8 & \bf 91.5 & \bf 84.8 & \bf 54.6 \\
    ToG (Opus-5) & 59.8 & 70.5 & 65.6 & \underline{53.9} \\
    \midrule
    Qwen2.5-7B & 46.8 & 42.2 & 58.8 & 36.8\\
    + Fine-tuning & \underline{72.2} & 79.5 & 78.0 & 48.9 \\
    \midrule
    Llama3.1-8B & 47.2 & 32.9 & 56.9 & 35.8 \\
    + Fine-tuning & 61.7 & \underline{84.0} & \underline{80.4} & 49.5 \\
    \bottomrule
    \end{tabular}
    }
    \vspace{-10px}
\end{table}

\vspace{-7px}
\subsection{Fine-tuning Results (RQ5)}
\vspace{-5px}

\textbf{Setup.} \ \ A practical limitation of the results above is their reliance on frontier-scale closed-source LLMs. To investigate whether PARSE can transfer to more lightweight models, we fine-tune Qwen2.5-7B and Llama3.1-8B on both the Prompt and Repair steps simultaneously. For the Prompt step, we train on (question, gold SPARQL) pairs drawn from the combined training sets of CWQ, GrailQA, and WebQSP. For the Repair step, we construct training data by perturbing the gold SPARQL queries, running the annotator on the perturbed versions to obtain structured annotations, and training the model to recover the gold query from its perturbed-and-annotated form. We run 3 epochs of supervised fine-tuning, taking approximately 12 hours per model. At evaluation time, each fine-tuned model is run through the full PARSE pipeline --- generating an initial draft and entering the repair loop if the annotator detects errors --- to measure how much of the gap with frontier models can be closed through fine-tuning. Further information on the fine-tuning setup can be found in \autoref{tab:sft-hyperparams}.

\textbf{Results.} \ \ \autoref{tab:finetuning_results_table} presents F1 scores before and after fine-tuning. Without fine-tuning, both 7B-scale models perform poorly with PARSE (Qwen2.5-7B: 46.8 on CWQ; Llama3.1-8B: 47.2), struggling to produce valid SPARQL even with the full prompt context and to properly update the draft based on feedback from the annotator. Fine-tuning substantially improves both: Qwen2.5-7B improves by +25.4 on CWQ and +37.3 on GrailQA; Llama3.1-8B improves by +51.1 on GrailQA and +23.5 on WebQSP. Our efficiency measurements with small-scale models presented in \autoref{tab:oss_latency_table} of \autoref{sec:appendix_additional_results} also shows that tuning also improves inference efficiency, with Qwen2.5-7B and Llama3.1-8B using 1.5 and 1.2 less number of LLM calls to reach a valid SPARQL output.

More notably, fine-tuned 7B models outperform ToG with Opus-5 in accuracy, on three of four benchmarks. On GrailQA, Llama3.1-8B achieves 84.0 F1 compared to ToG's 70.5; on CWQ, fine-tuned Qwen2.5-7B reaches 72.2 versus ToG's 59.8. The sole exception is WebQuestions, where ToG with Opus-5 retains a slight edge (53.9 vs.\ 48.9 and 49.5), likely due to the benchmark's strong reliance on precise semantic interpretation over structural complexity.

A gap remains between the fine-tuned small models and PARSE with Opus-5, indicating that the frontier model's stronger semantic understanding and instruction-following capability still provide meaningful value. Nevertheless, these results demonstrate that PARSE's two-step interface of drafting and repairing is amenable to supervised training, offering a practical deployment path when frontier API costs are prohibitive.

\vspace{-5px}
\section{Conclusion}
\vspace{-5px}

The dominant paradigm in KGQA literature involves \textit{triple-walking}, where the LLM structurally walks through a sequence of relational hops on the KG in a triple-by-triple manner. Despite great success, this procedure is expensive: each hop is a fresh LLM call listing a large list of possible paths, and a wrong turn in the walk can easily compound into unnecessary inference cost. In this work, we present PARSE, a framework that incorporates a fast deterministic annotator that provides LLM feedback for iterative SPARQL refinement. The annotator operates without any LLM calls, and turns every cause of failure into localized, KG-grounded feedback that the LLM can act on directly. Across four Freebase benchmarks, we find that our annotate-and-repair approach substantially outperforms triple-walking methods while significantly reducing inference cost, and can also be trained with 7B models to outperform frontier-scale KGQA systems. This reveals that a verifiable interface can drive reliable multi-hop reasoning over knowledge graphs.

\textbf{Limitations.} \ \ Our work assumes topic-entity linking is solved upstream, consistent with standard practice in the KGQA literature~\cite{(dog)li2025decoding, (rog)luo2024reasoning, (tog)sun2024think, (eog)yan2026explore}, but this implies the reported accuracy does not reflect end-to-end performance when entity linking errors are present. A natural extension is to integrate PARSE with an external entity linker, or to study whether our annotator's feedback can help recover from errors in entity linking as well. Our evaluation is also limited to Freebase and we have not yet verified how PARSE transfers to knowledge graphs with different schema or mediator-node patterns. We see this as a promising direction as the annotator's design is KG-agnostic in principle, making broader cross-KG evaluation a natural next step. Finally, as PARSE is equipped with an efficient, verifiable annotator that can provide dense, structurally-grounded feedback at low cost, tuning small-scale models via reinforcement learning against this feedback signal~\cite{(grpo)shao2024deepseekmath} is another direction that naturally arises --- an avenue we leave to future work as a way to further close the gap with frontier-scale models.

\section*{Acknowledgements}
\vspace{-5px}
We used generative AI tools to assist with improving the clarity and presentation of the manuscript. All AI-assisted content was reviewed and verified by the authors, who take full responsibility for the final manuscript and its scientific claims.

\bibliography{references}
\bibliographystyle{abbrv}

\newpage
\appendix

\section{Qualitative Examples}\label{sec:append_examples}

Figure~\ref{fig:qualitative} demonstrates the structural corrections made by PARSE in three representative traces from our experiments. The locomotive-class question is a clean instance of a \textit{hallucinated relation}: the draft's \texttt{top\_speed} predicate does not exist anywhere in the graph, and the annotator's alternative-retrieval mechanism supplies the real relation (\texttt{maximum\_speed}) in its place. The other two are \textit{misapplied relations}: \texttt{plays\_produced} and \texttt{continent} are both real Freebase relations, just not the correct relations that can connect the anchor to the answer given previous constraints of the SPARQL draft. In each case, the annotator localizes the fault, based on which the LLM can perform the next repair step. All three repairs immediately lead to the correct SPARQL that exactly matches the respective gold answer sets.

\newtcolorbox{stagebox}[1]{
  colframe=black!45, colback=#1, boxrule=0.3pt, arc=0.5mm,
  left=2pt, right=2pt, top=1pt, bottom=1pt,
  before skip=1pt, after skip=0pt,
}
\newtcolorbox{stageboxtitle}[3]{
  colframe=black!45, colback=#1, boxrule=0.3pt, arc=0.5mm,
  left=2pt, right=2pt, top=1pt, bottom=1pt,
  coltitle=black,
  colbacktitle=#2, valign=top,
  title={#3}
}

\begin{figure}[!h]
\centering
\begin{minipage}[t]{0.325\textwidth}
\centering

\vspace*{-44px}
\begin{stagebox}{black!8}
\footnotesize
\textbf{Question:} Which play is produced by \textit{the Illusion}?
\end{stagebox}

\vspace*{16px}
\begin{stageboxtitle}{red!10}{red!20}{\footnotesize\textbf{Draft} $\to$ 0 results}
\ttfamily\fontsize{4pt}{4pt}\selectfont
SELECT DISTINCT ?x WHERE \{\\
\hspace*{1mm}?x type.object.type theater.play .\\
\hspace*{1mm}m.0yrlqjm theater\_company.plays\_produced ?x .\\
\}
\end{stageboxtitle}

\vspace*{-6px}
\begin{stageboxtitle}{orange!10}{orange!20}{\footnotesize\textbf{Annotated Draft}}
\ttfamily\fontsize{4pt}{4pt}\selectfont
SELECT DISTINCT ?x WHERE \{\\
\hspace*{1mm}?x type.object.type theater.play .\\
\hspace*{1mm}m.0yrlqjm theater\_company.plays\_produced ?x .\\
\hspace*{1mm}\textcolor{red!60!black}{\# nothing connects m.0yrlqjm and ?x;}\\
\hspace*{1mm}\textcolor{red!60!black}{\# from m.0yrlqjm (theater.theater\_production)}\\
\hspace*{1mm}\textcolor{red!60!black}{\# the KG has: play}\\
\hspace*{1mm}\textcolor{red!60!black}{\# these connect the other way, from ?x to m.0yrlqjm}\\
\}
\end{stageboxtitle}

\vspace*{-8px}
\begin{stageboxtitle}{green!10}{green!20}{\footnotesize\textbf{Repair} $\to$ 1 result, exact match to gold}
\ttfamily\fontsize{4pt}{4pt}\selectfont
SELECT DISTINCT ?x WHERE \{\\
\hspace*{1mm}?x type.object.type theater.play .\\
\hspace*{1mm}m.0yrlqjm theater\_production.play ?x .\\
\}
\end{stageboxtitle}
\end{minipage}
\hfill
\begin{minipage}[t]{0.325\textwidth}
\centering

\vspace*{-44px}
\begin{stagebox}{black!8}
\footnotesize
\textbf{Question:} What is the locomotive class with a maximum speed of 120.0?
\end{stagebox}

\vspace*{6.5px}
\begin{stageboxtitle}{red!10}{red!20}{\footnotesize\textbf{Draft} $\to$ 0 results}
\ttfamily\fontsize{4pt}{4pt}\selectfont
SELECT DISTINCT ?x WHERE \{\\
\hspace*{1mm}?x type.object.type rail.locomotive\_class .\\
\hspace*{1mm}?x rail.locomotive\_class.top\_speed ?y .\\
\hspace*{1mm}FILTER (?y{=}"120.0"\textasciicircum{}\textasciicircum{}xsd:float)\\
\}
\end{stageboxtitle}

\vspace*{-9px}
\begin{stageboxtitle}{orange!10}{orange!20}{\footnotesize\textbf{Annotated Draft}}
\ttfamily\fontsize{4pt}{4pt}\selectfont
SELECT DISTINCT ?x WHERE \{\\
\hspace*{1mm}?x type.object.type rail.locomotive\_class .\\
\hspace*{1mm}?x rail.locomotive\_class.top\_speed ?y .\\
\hspace*{1mm}\textcolor{red!60!black}{\# no property top\_speed on rail.locomotive\_class;}\\
\hspace*{1mm}\textcolor{red!60!black}{\# from ?x (rail.locomotive\_class)}\\
\hspace*{1mm}\textcolor{red!60!black}{\# the KG has: maximum\_speed, parent\_class}\\
\hspace*{1mm}\textcolor{red!60!black}{\# gauge, introduced, length}\\
\hspace*{1mm}FILTER (?y{=}"120.0"\textasciicircum{}\textasciicircum{}xsd:float)\\
\}
\end{stageboxtitle}

\vspace*{-10px}
\begin{stageboxtitle}{green!10}{green!20}{\footnotesize\textbf{Repair} $\to$ 17 results, exact match to gold}
\ttfamily\fontsize{4pt}{4pt}\selectfont
SELECT DISTINCT ?x WHERE \{\\
\hspace*{1mm}?x type.object.type rail.locomotive\_class .\\
\hspace*{1mm}?x rail.locomotive\_class.maximum\_speed ?y .\\
\hspace*{1mm}FILTER (?y{=}"120.0"\textasciicircum{}\textasciicircum{}xsd:float)\\
\}
\end{stageboxtitle}
\end{minipage}
\hfill
\begin{minipage}[t]{0.325\textwidth}
\centering
\begin{stagebox}{black!8}
\footnotesize
\textbf{Question:} Which area the Dominican Republic belongs to hosted the 2014 FINA Men's Water Polo World League?
\end{stagebox}

\vspace*{-4.5px}
\begin{stageboxtitle}{red!10}{red!20}{\footnotesize\textbf{Draft} $\to$ 0 results}
\ttfamily\fontsize{4pt}{4pt}\selectfont
SELECT DISTINCT ?x WHERE \{\\
\hspace*{1mm}m.027rn base.locations.countries.continent ?x .\\
\hspace*{1mm}?x location.location.events m.010fgz\_z .\\
\hspace*{1mm}FILTER (?x{!=}m.027rn)\\
\}
\end{stageboxtitle}

\vspace*{-10px}
\begin{stageboxtitle}{orange!10}{orange!20}{\footnotesize\textbf{Annotated Draft}}
\ttfamily\fontsize{4pt}{4pt}\selectfont
SELECT DISTINCT ?x WHERE \{\\
\hspace*{1mm}m.027rn base.locations.countries.continent ?x .\\
\hspace*{1mm}?x location.location.events m.010fgz\_z .\\
\hspace*{1mm}\textcolor{red!60!black}{\# nothing connects ?x and m.010fgz\_z;}\\
\hspace*{1mm}\textcolor{red!60!black}{\# events IS a real property of m.010fgz\_z}\\
\hspace*{1mm}\textcolor{red!60!black}{\# but is ruled out by other constraints on ?x above}\\
\hspace*{1mm}\textcolor{red!60!black}{\# fix those lines rather than this one}\\
\hspace*{1mm}FILTER (?x{!=}m.027rn)\\
\}
\end{stageboxtitle}

\vspace*{-10px}
\begin{stageboxtitle}{green!10}{green!20}{\footnotesize\textbf{Repair} $\to$ 1 result, exact match to gold}
\ttfamily\fontsize{4pt}{4pt}\selectfont
SELECT DISTINCT ?x WHERE \{\\
\hspace*{1mm}m.027rn location.location.containedby ?x .\\
\hspace*{1mm}?x location.location.events m.010fgz\_z .\\
\hspace*{1mm}FILTER (?x{!=}m.027rn)\\
\}
\end{stageboxtitle}
\end{minipage}
\caption{Three worked traces of the Prompt$\to$Annotate$\to$Repair pipeline in PARSE using Opus-5. For each question shown in each column, the initial draft returns no results; the annotator localizes the flaw and adds inline comments, offering alternative relations drawn from the KG; the LLM then repairs the draft, yielding a SPARQL query that executes to the gold answer set.}
\label{fig:qualitative}
\vspace{-10px}
\end{figure}

\section{Dataset Statistics}\label{sec:app_dataset_statistics}

Table~\ref{tab:freebase_datasets_detail} summarizes the four Freebase benchmarks used throughout our evaluation. CWQ and GrailQA are the largest and most structurally demanding, requiring compositional and multi-hop reasoning respectively; WebQSP and WebQuestions are comparatively simple, 1--2 hop benchmarks. Three of the four datasets ship with gold SPARQL queries alongside their natural-language questions, which we use both for BM25 demonstration retrieval (\S4.1) and for constructing supervised fine-tuning data (\S5.5). WebQuestions is the exception: it provides only gold answer entities, not gold queries, so it is excluded from the demonstration pool and from fine-tuning. During evaluation on WebQuestions, we use the training set of WebQSP as the demonstration pool.

\begin{table}[!h]
    \centering
    \vspace{-5px}
    \caption{Freebase KGQA dataset statistics.}
    \label{tab:freebase_datasets_detail}
    \vspace{5px}
    \resizebox{.8\linewidth}{!}{
    \begin{tabular}{lrrll}
    \toprule
    \textbf{Dataset} & \textbf{Train} & \textbf{Test} & \textbf{Complexity} & \textbf{Has gold-SPARQL?} \\
    \midrule
    CWQ~\cite{(cwq)talmor2018web}            & 27,639 & 3,531  & Compositional & \cmark \\
    GrailQA~\cite{(grailqa)gu2021beyond}       & 44,337 & 1,000  & Multi-hop & \cmark \\
    WebQSP~\cite{(webqsp)yih2016webqsp}         & 3,098  & 1,639  & 1-2 hops & \cmark \\
    WebQuestions~\cite{(webquestions)berant2013semantic}   & 3,778  & 2,032  & Simple & \xmark \\
    \midrule
    \textbf{Total} & \textbf{78,852} & \textbf{12,063} & & \\
    \bottomrule
    \end{tabular}
    }
\end{table}

\section{Fine-tuning Setup and Hyperparameters}

Table~\ref{tab:sft-hyperparams} lists the full configuration used to fine-tune Qwen2.5-7B and Llama3.1-8B for PARSE (\S5.5). A single training run covers both roles: draft pairs (question, gold SPARQL) and repair pairs (perturbed query with annotator feedback, gold query) are combined into one dataset of 107,554 examples, split 106,554/1,000 for train/validation with a fixed seed of 42. Loss is computed only on the target span and end-of-sequence token, with the prompt masked out, so gradients are never taken with respect to the schema context, demonstrations, or annotator feedback provided as input. We use AdamW with a linear learning-rate decay to zero over 3 epochs (9,990 optimizer steps total), and select the final checkpoint by end-to-end F1 on a held-out 150-row validation slice rather than by validation loss, since the two do not always agree once the model is evaluated through the full repair loop rather than in a single forward pass. Training was run on 8 A100-40GB GPUs under FSDP full-sharding with activation checkpointing, taking approximately 12 hours per model.

\begin{table}[!h]
    \centering
    \vspace{-5px}
    \caption{Supervised fine-tuning configuration used to train 7B-scale models (Qwen2.5-7B and Llama3.1-8B) for PARSE. One training run serves both roles (draft and repair), and the loss is taken on the target span only.}
    \label{tab:sft-hyperparams}
    \vspace{10px}
    \resizebox{\linewidth}{!}{
    \begin{tabular}{@{}ll@{}}
        \toprule
        \textbf{Setting} & \textbf{Value} \\
        \midrule
        \multicolumn{2}{c}{\emph{Dataset}} \\
        \midrule
        Draft pairs                & 57{,}015 (from CWQ 20{,}310; GrailQA 34{,}426; WebQSP 2{,}279) \\
        Repair pairs               & 50{,}539 (from CWQ 19{,}863; GrailQA 28{,}660; WebQSP 2{,}016) \\
        Total / train / validation & 107{,}554 / 106{,}554 / 1{,}000 (random split, seed 42) \\
        Supervision                & perturbed gold-SPARQL + annotator notes \\
        Sequence length            & 4{,}096 tokens; prompt-only left truncation \\
        Loss mask                  & prompt is masked, only trained on target span and EOS\\
        \midrule
        \multicolumn{2}{c}{\emph{Optimization}} \\
        \midrule
        Optimizer                  & AdamW (\texttt{adamw\_torch}), $\beta=(0.9, 0.999)$, $\epsilon=10^{-8}$ \\
        Learning rate              & $2\times10^{-5}$, linear decay to 0 \\
        Warmup                     & ratio 0.1 (999 steps) \\
        Weight decay               & 0.01 \\
        Gradient clipping          & 1.0 (max grad norm) \\
        Epochs                     & 3 \\
        Batch size                 & 1 per device $\times$ 4 gradient accumulation $\times$ 8 ranks $=$ 32 effective \\
        Optimizer steps            & 3{,}330 per epoch; 9{,}990 total \\
        Seed                       & 42 \\
        \midrule
        \multicolumn{2}{c}{\emph{System}} \\
        \midrule
        Hardware                   & 8 $\times$ NVIDIA A100-SXM4-40GB \\
        Precision                  & bfloat16 \\
        Parallelism                & PyTorch FSDP \texttt{full\_shard auto\_wrap}, 8-way, no CPU offload \\
        Activation checkpointing   & on (\texttt{use\_reentrant=False}) \\
        Allocator                  & \texttt{expandable\_segments:True} \\
        Wall-clock                 & $\approx$12\,h \\
        \midrule
        \multicolumn{2}{c}{\emph{Checkpointing and Model Selection}} \\
        \midrule
        Evaluation                 & once per epoch (plus one before training) \\
        Checkpoints                & every 1{,}110 steps (divides the 3{,}330-step epoch); all kept \\
        Epoch selected by          & end-to-end F1-score on a 150-row validation slice \\
        \bottomrule
    \end{tabular}
    }
\end{table}

\section{Additional Experimental Results}\label{sec:appendix_additional_results}
\vspace{-5px}

\subsection{Accuracy with Standard Deviations}
\vspace{-5px}
Table~\ref{tab:parse_results_with_stdev} reports the full accuracy results from Table~\ref{tab:final_results_table} with standard deviations over the three runs described in \S5.1. Variance is small across all models and benchmarks, with standard deviations of 0.5 Hit@1 or below in every cell and typically under 0.3; this indicates that PARSE's accuracy is not meaningfully sensitive to sampling stochasticity at temperature 1.0, and that the comparisons in Table~\ref{tab:final_results_table} reflect stable differences between methods rather than noise.

\begin{table}[!h]
  \vspace{-5px}
  \centering
  \caption{KGQA accuracy of PARSE across four Freebase benchmarks with standard deviations.}
  \label{tab:parse_results_with_stdev}
  \vspace{5px}
  \resizebox{\linewidth}{!}{
  \begin{tabular}{r|cccccccc}
  \toprule
  \multirow{2}{*}{\textbf{Model}} & \multicolumn{2}{c}{\textbf{CWQ}} & \multicolumn{2}{c}{\textbf{GrailQA}} & \multicolumn{2}{c}{\textbf{WebQSP}} & \multicolumn{2}{c}{\textbf{WebQuestions}}\\
  & Hit@1 & F1 & Hit@1 & F1 & Hit@1 & F1 & Hit@1 & F1 \\
  \midrule
  Haiku-4.5 & 79.6$\pm$0.2 & 71.3$\pm$0.2 & 87.6$\pm$0.5 & 85.1$\pm$0.6 & 85.8$\pm$0.2 & 77.9$\pm$0.2 & 66.9$\pm$0.3 & 50.0$\pm$0.3 \\
  Sonnet-5 & 87.5$\pm$0.2 & 79.5$\pm$0.1 & 91.6$\pm$0.4 & 89.3$\pm$0.2 & 88.2$\pm$0.2 & 81.7$\pm$0.4 & 69.2$\pm$0.1 & 52.4$\pm$0.2 \\
  Opus-5 & 91.2$\pm$0.1 & 83.8$\pm$0.1 & 93.3$\pm$0.2 & 91.5$\pm$0.2 & 90.7$\pm$0.3 & 84.8$\pm$0.3 & 71.5$\pm$0.1 & 54.6$\pm$0.2 \\
  \bottomrule
  \end{tabular}
  }
\end{table}

\subsection{Per-Dataset Inference and Financial Cost}
\vspace{-5px}
Table~\ref{tab:full_latency_table} breaks down the aggregate efficiency comparison from Table~\ref{tab:latency_table} by individual benchmark, and additionally reports the total USD cost of running each full test set, computed from published per-token API pricing for each model tier. The reduction PARSE achieves over ToG holds across every benchmark and every model, though its magnitude varies with question complexity: reductions are largest on CWQ, where ToG's cost scales with the greatest reasoning depth and PARSE still resolves most questions within one or two repair rounds, and comparatively smaller on WebQuestions, where ToG's own traversal is already shallow. In dollar terms, the gap is substantial in absolute size even where the multiplicative reduction is smaller: for example, at the Sonnet-5 tier, PARSE reduces per-test-set cost from \$380.16 to \$87.38 on CWQ alone (a $\times$4.4 reduction), and every model/benchmark combination shows PARSE at a lower absolute dollar cost than ToG despite Sonnet-5's more verbose output tokens partially offsetting its call-count savings.

\begin{table}[!h]
      \centering
      \caption{Inference cost of PARSE vs. ToG across three Claude models and four benchmarks. Calls = LLM invocations, In/Out Tokens = input and output token counts (reasoning tokens are included in Out Tokens on both sides), Time = seconds to finalize an answer; all four are per-question means. Cost = total USD to run the full test set, at \$1/\$5 (Haiku-4.5), \$3/\$15 (Sonnet-5) and \$5/\$25 (Opus-5) per MTok input/output. Reduction = ToG / PARSE ratios.}
      \label{tab:full_latency_table}
      \vspace{5px}
      \resizebox{\linewidth}{!}{
      \begin{tabular}{cc|ccccc|ccccc|ccccc|ccccc}
      \toprule
      \multirow{2}{*}{\textbf{Model}} & \multirow{2}{*}{\textbf{Method}} & \multicolumn{5}{c|}{\textbf{CWQ}} & \multicolumn{5}{c|}{\textbf{GrailQA}} & \multicolumn{5}{c|}{\textbf{WebQSP}} & \multicolumn{5}{c}{\textbf{WebQuestions}}\\
      & & Calls & In Tok & Out Tok & Time & Cost & Calls & In Tok & Out Tok & Time & Cost & Calls & In Tok & Out Tok & Time & Cost & Calls & In Tok & Out Tok & Time & Cost \\
      \midrule
      \multirow{3.5}{*}{Haiku-4.5} & ToG & 9.7 & 12,519 & 2,122 & 24.9 & 81.67 & 4.5 & 4,708 & 885 & 10.1 & 9.14 & 6.0 & 8,241 & 1,194 & 14.6 & 23.29 & 6.5 & 8,744 & 1,320 & 15.9 & 31.18 \\
      & Ours & 2.2 & 4,044 & 286 & 4.5 & 17.92 & 1.6 & 1,909 & 149 & 3.3 & 2.65 & 1.5 & 2,578 & 145 & 2.6 & 5.38 & 2.0 & 3,266 & 204 & 3.5 & 8.71 \\
      \cmidrule{2-22}
      & Reduction & $\times$4.4 & $\times$3.1 & $\times$7.4 & $\times$5.5 & $\times$4.6 & $\times$2.8 & $\times$2.5 & $\times$5.9 & $\times$3.1 & $\times$3.4 & $\times$4.0 & $\times$3.2 & $\times$8.2 & $\times$5.6 & $\times$4.3 & 3.2 & $\times$2.7 & $\times$6.5 & $\times$4.5 & $\times$3.6\\
      \midrule
      \multirow{3.5}{*}{Sonnet-5} & ToG & 10.3 & 18,293 & 3,518 & 49.9 & 380.16 & 4.5 & 6,532 & 1,332 & 19.0 & 39.59 & 6.1 & 11,080 & 1,673 & 25.5 & 95.62 & 6.8 & 12,061 & 1,979 & 29.4 & 133.86 \\
      & Ours & 1.6 & 4,014 & 976 & 13.0 & 87.38 & 1.3 & 2,132 & 349 & 6.0 & 11.60 & 1.2 & 2,863 & 351 & 6.0 & 22.57 & 1.5 & 3,387 & 1,143 & 15.2 & 55.50 \\
      \cmidrule{2-22}
      & Reduction & $\times$6.4 & $\times$4.6 & $\times$3.6 & $\times$3.8 & $\times$4.4 & $\times$3.5 & $\times$3.1 & $\times$3.8 & $\times$3.2 & $\times$3.4 & $\times$5.1 & $\times$3.9 & $\times$4.8 & $\times$4.2 & $\times$4.2 & $\times$4.5 & $\times$3.6 & $\times$1.7 & $\times$1.9 & $\times$2.4\\
      \midrule
      \multirow{3.5}{*}{Opus-5} & ToG & 9.0 & 15,319 & 3,786 & 57.2 & 604.68 & 4.2 & 5,821 & 1,524 & 22.7 & 67.23 & 5.6 & 10,008 & 1,939 & 31.1 & 161.50 & 6.2 & 10,771 & 2,243 & 35.4 & 223.38 \\
      & Ours & 1.4 & 3,549 & 654 & 9.3 & 111.67 & 1.3 & 2,041 & 386 & 6.1 & 19.80 & 1.1 & 2,654 & 247 & 4.2 & 31.70 & 1.4 & 3,062 & 533 & 8.0 & 58.21 \\
      \cmidrule{2-22}
      & Reduction & $\times$6.4 & $\times$4.3 & $\times$5.8 & $\times$6.2 & $\times$5.4 & $\times$3.2 & $\times$2.9 & $\times$3.9 & $\times$3.7 & $\times$3.4 & $\times$5.1 & $\times$3.8 & $\times$7.9 & $\times$7.4 & $\times$5.1 & $\times$4.4 & $\times$3.5 & $\times$4.2 & $\times$4.4 & $\times$3.8\\
      \bottomrule
      \end{tabular}
      }
  \end{table}

\subsection{Ablation Efficiency Measurements}
\vspace{-5px}
Table~\ref{tab:ablation_latency_table} reports the per-question efficiency and dollar cost underlying the accuracy ablation in Table~\ref{tab:agentic_ablation_table_with_efficiency}, isolating the cost contribution of the KG-context and repair-loop components independently. Two patterns stand out. First, disabling context roughly doubles the number of repair rounds needed once the loop is enabled: on CWQ, the average call count rises from 1.4 (full configuration) to 1.7 (repair loop alone, no context), and output tokens more than triple (654 to 1,147), since each repair round without a relation vocabulary to draw from is more likely to fail and require a further round. Second, this makes the full configuration cheaper in absolute dollar terms than the context-free repair-loop condition despite using more input tokens per call: on CWQ, the full configuration costs \$111.67 per test set versus \$125.86 for repair without context, and on GrailQA the gap is even larger (\$19.80 versus \$35.38). Combined with the accuracy results in Table~\ref{tab:agentic_ablation_table_with_efficiency}, this indicates that providing context is not merely an accuracy improvement traded off against extra prompt length, but a strict efficiency improvement as well: the added input tokens are more than offset by the reduction in repair rounds and their associated output tokens.

\begin{table}[!h]
      \centering
      \caption{Efficiency measurements from our ablation runs (results in \autoref{tab:agentic_ablation_table_with_efficiency}). Calls = LLM invocations, In/Out Tokens = input and output token counts (reasoning tokens also count in Out Tokens), Time = seconds to reach an answer; these metrics are per-question means. Cost = total USD to run the full test set at \$5/\$25 per MTok input/output pricing for Opus-5.}
      \label{tab:ablation_latency_table}
      \vspace{5px}
      \resizebox{\linewidth}{!}{
      \begin{tabular}{cc|ccccc|ccccc|ccccc|ccccc}
      \toprule
      \textbf{KG-Context} & \textbf{Repair} & \multicolumn{5}{c|}{\textbf{CWQ}} & \multicolumn{5}{c|}{\textbf{GrailQA}} & \multicolumn{5}{c|}{\textbf{WebQSP}} & \multicolumn{5}{c}{\textbf{WebQuestions}}\\
      \textbf{in Prompt} & \textbf{Loop} & Calls & In Tok & Out Tok & Time & Cost & Calls & In Tok & Out Tok & Time & Cost & Calls & In Tok & Out Tok & Time & Cost & Calls & In Tok & Out Tok & Time & Cost \\
      \midrule
      \xmark & \xmark & 1.0 & 909 & 506 & 7.1 & 56.32 & 1.0 & 895 & 542 & 7.4 & 18.05 & 1.0 & 884 & 267 & 4.4 & 18.20 & 1.0 & 884 & 321 & 5.1 & 25.30 \\
      \cmark & \xmark & 1.0 & 2,554 & 352 & 5.2 & 70.66 & 1.0 & 1,758 & 203 & 3.4 & 13.88 & 1.0 & 2,390 & 166 & 3.0 & 26.42 & 1.0 & 2,372 & 208 & 3.6 & 34.67 \\
      \xmark & \cmark & 1.7 & 1,951 & 1,147 & 15.9 & 125.86 & 1.9 & 1,487 & 1,117 & 15.6 & 35.38 & 1.2 & 1,047 & 428 & 6.5 & 26.14 & 1.4 & 1,220 & 647 & 9.5 & 45.28 \\
      \midrule
      {\cmark} & {\cmark} & {1.4} & {3,549} & {654} & {9.3} & {111.67} & {1.3} & {2,041} & {386} & {6.1} & {19.80} & {1.1} & {2,654} & {247} & {4.2} & {31.70} & {1.4} & {3,062} & {533} & {8.0} & {58.21} \\
      \bottomrule
      \end{tabular}
      }
      \vspace{-5px}
  \end{table}

\subsection{SFT Results with Cost Measurements}
\vspace{-5px}
Table~\ref{tab:finetuning_results_table_with_efficiency} reproduces the supervised fine-tuning comparison from \S5.5 (Table~\ref{tab:finetuning_results_table}) alongside its Opus-5 ToG and PARSE reference rows, together with the efficiency of the fine-tuned models themselves. Fine-tuning closes most of the gap to frontier-scale PARSE while remaining substantially cheaper per question than either frontier configuration: fine-tuned Llama3.1-8B, for instance, uses only 1.7 LLM calls and 2,362 output tokens per question on average, a fraction of ToG's (Opus-5) 7.1 calls and 2,759 output tokens. The remaining gap to PARSE-Opus-5 is smallest on WebQuestions (5--6 F1 for both backbones) despite this being the one benchmark without gold-SPARQL supervision, and largest on CWQ, where compositional multi-hop structure appears to benefit most from the semantic and instruction-following strength of a frontier-scale backbone rather than from additional query supervision.

\begin{table}[!h]
    \centering
    \vspace{-5px}
    \caption{F1 scores from PARSE before and after fine-tuning 7B-scale models. ToG and PARSE rows use Opus-5. With fine-tuning, small models can outperform ToG with a frontier-scale LLM on three of four benchmarks. The Time column for small models show amortized wall-clock time under batched inference, and are thus not directly comparable to latency of ToG and PARSE.}
    \label{tab:finetuning_results_table_with_efficiency}
    \vspace{5px}
    \resizebox{\linewidth}{!}{
    \begin{tabular}{r|cccc|cccc}
    \toprule
    \multirow{2}{*}{\textbf{Model}} & \multirow{2}{*}{\textbf{CWQ}} & \multirow{2}{*}{\textbf{GrailQA}} & \multirow{2}{*}{\textbf{WebQSP}} & \multirow{2}{*}{\textbf{WebQuestions}} & \multicolumn{4}{c}{\textbf{Efficiency (averaged over all datasets)}}\\
    & & & & & LLM Calls & In Tokens & Out Tokens & Time (s) \\ 
    \midrule
    Qwen2.5-7B & 46.8 & 42.2 & 58.8 & 36.8 & 3.3 & 4,328 & 381 & 0.3\\
    + Fine-tuning & 72.2 & 79.5 & 78.0 & 48.9 & 1.8 & 2,638 & 139 & 0.2\\
    \midrule
    Llama3.1-8B & 47.2 & 32.9 & 56.9 & 35.8 & 2.9 & 3,478 & 409 & 0.2\\
    + Fine-tuning & 61.7 & 84.0 & 80.4 & 49.5 & 1.7 & 2,362 & 129 & 0.1\\
    \midrule
    ToG (Opus-5) & 59.8 & 70.5 & 65.6 & 53.9 & 7.1 & 11,973 & 2,759 & 42.4\\
    PARSE (Opus-5) & 83.8 & 91.5 & 84.8 & 54.6 & 1.3 & 3,052 & 506 & 7.5 \\
    \bottomrule
    \end{tabular}
    }
    \vspace{-5px}
\end{table}

\subsection{Inference Cost of Fine-tuned models}
\vspace{-5px}
\autoref{tab:oss_latency_table} reports inference cost for the fine-tuned 7B models before and after SFT, run locally under batched vLLM inference; the Time column therefore reflects throughput, not the wall-clock latency a single user would experience, and is not directly comparable to the latency values from frontier-scale models. Fine-tuning reduces both call count and output tokens substantially for both backbones and across all four benchmarks, with the largest gains concentrated on output tokens: Llama3.1-8B's output tokens on GrailQA drop by $\times$6.9, the largest single reduction in the table, consistent with the fine-tuned model learning to stop redrafting once its structural errors are largely eliminated rather than producing verbose repair traces.

\begin{table}[!h]
    \vspace{-5px}
    \centering
    \caption{Inference cost of PARSE distilled into open-weight backbones, before vs.\ after supervised fine-tuning, across four benchmarks. The PARSE setup is fixed, and only the weights differ. Calls = LLM invocations, In/Out Tokens = input and output token counts, Time = seconds to finalize an answer; all four are per-question means. Reduction = untuned / PARSE ratios. Cost is omitted: these runs are local. Time is throughput, not latency: generation is done by a vLLM engine in batches.}
    \label{tab:oss_latency_table}
    \vspace{5px}
    \resizebox{\linewidth}{!}{
    \begin{tabular}{cc|cccc|cccc|cccc|cccc}
    \toprule
    \multirow{2}{*}{\textbf{Backbone}} & \multirow{2}{*}{\textbf{Weights}} & \multicolumn{4}{c|}{\textbf{CWQ}} & \multicolumn{4}{c|}{\textbf{GrailQA}} & \multicolumn{4}{c|}{\textbf{WebQSP}} & \multicolumn{4}{c}{\textbf{WebQuestions}}\\
    & & Calls & In Tok & Out Tok & Time & Calls & In Tok & Out Tok & Time & Calls & In Tok & Out Tok & Time & Calls & In Tok & Out Tok & Time \\
    \midrule
    \multirow{3.5}{*}{Qwen2.5-7B} & Base & 3.8 & 5,413 & 482 & 0.267 & 3.8 & 3,301 & 380 & 0.485 & 2.6 & 3,416 & 259 & 0.190 & 2.9 & 3,820 & 317 & 0.173 \\
    & Fine-tuned & 2.0 & 2,965 & 168 & 0.151 & 1.6 & 1,741 & 109 & 0.411 & 1.7 & 2,470 & 112 & 0.120 & 1.9 & 2,686 & 128 & 0.116 \\
    \cmidrule{2-18}
    & Reduction & $\times$1.9 & $\times$1.8 & $\times$2.9 & $\times$1.8 & $\times$2.4 & $\times$1.9 & $\times$3.5 & $\times$1.2 & $\times$1.5 & $\times$1.4 & $\times$2.3 & $\times$1.6 & $\times$1.5 & $\times$1.4 & $\times$2.5 & $\times$1.5\\
    \midrule
    \multirow{3.5}{*}{Llama-3.1-8B} & Base & 3.1 & 4,221 & 475 & 0.219 & 4.3 & 3,118 & 547 & 0.301 & 2.2 & 2,858 & 286 & 0.239 & 2.4 & 2,960 & 335 & 0.164 \\
    & Fine-tuned & 2.1 & 2,907 & 184 & 0.146 & 1.3 & 1,385 & 79 & 0.301 & 1.4 & 1,983 & 85 & 0.103 & 1.6 & 2,268 & 101 & 0.106 \\
    \cmidrule{2-18}
    & Reduction & $\times$1.5 & $\times$1.5 & $\times$2.6 & $\times$1.5 & $\times$3.3 & $\times$2.3 & $\times$6.9 & $\times$1.0 & $\times$1.6 & $\times$1.4 & $\times$3.4 & $\times$2.3 & $\times$1.5 & $\times$1.3 & $\times$3.3 &
    $\times$1.5\\
    \bottomrule
    \end{tabular}
    }
\end{table}

\begin{figure}[!t]
  \centering
  \begin{subfigure}[b]{0.325\textwidth}
      \centering
      \includegraphics[width=\textwidth]{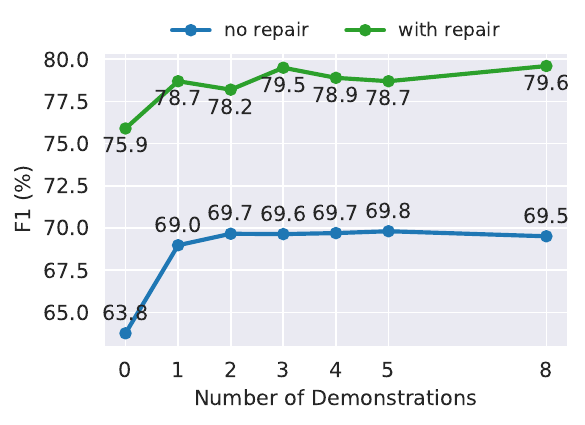}
  \end{subfigure}
  \hfill
  \begin{subfigure}[b]{0.325\textwidth}
      \centering
      \includegraphics[width=\textwidth]{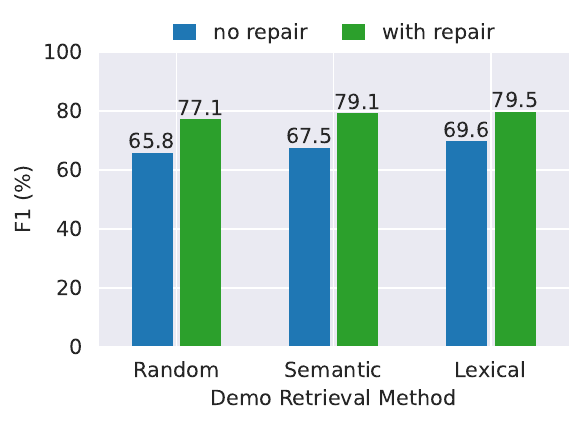}
  \end{subfigure}
  \hfill
  \begin{subfigure}[b]{0.325\textwidth}
      \centering
      \includegraphics[width=\textwidth]{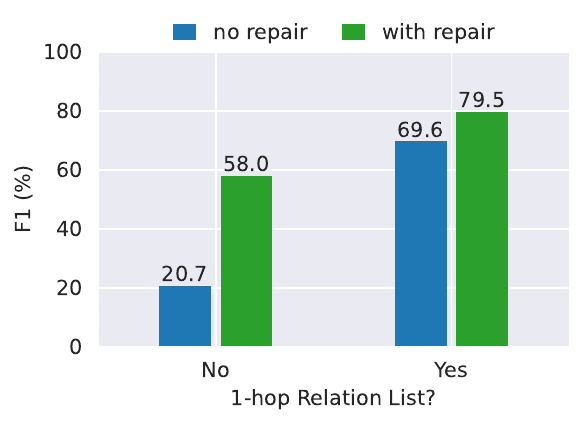}
  \end{subfigure}
  \\
  \begin{subfigure}[b]{0.325\textwidth}
      \centering
      \includegraphics[width=\textwidth]{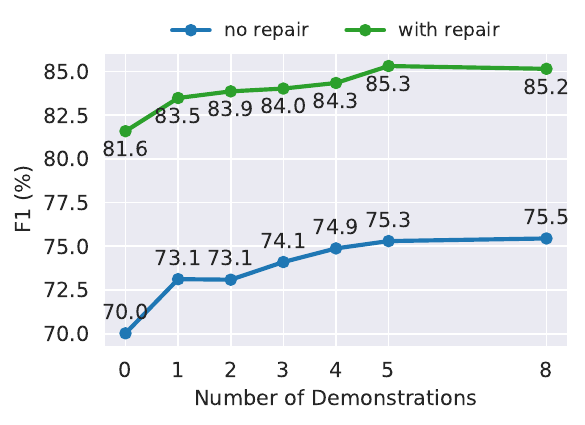}
  \end{subfigure}
  \hfill
  \begin{subfigure}[b]{0.325\textwidth}
      \centering
      \includegraphics[width=\textwidth]{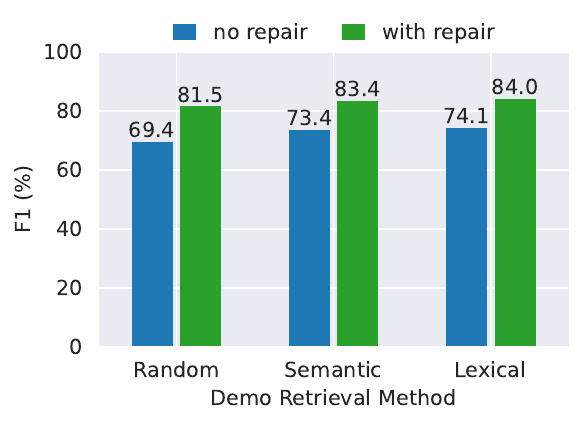}
  \end{subfigure}
  \hfill
  \begin{subfigure}[b]{0.325\textwidth}
      \centering
      \includegraphics[width=\textwidth]{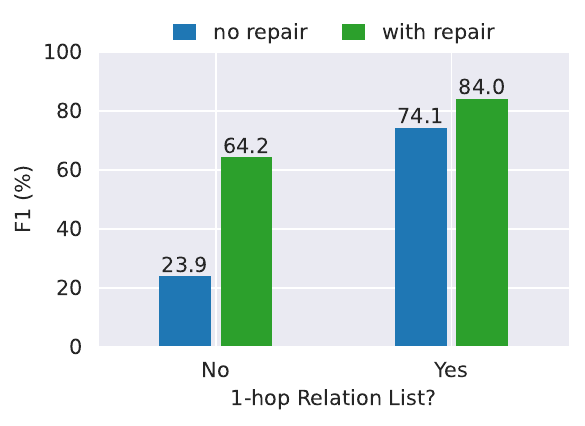}
  \end{subfigure}
  \caption{Ablation results with GrailQA analogous to \autoref{fig:context_ablation_studies}, but with fine-tuned Qwen2.5-7B (top row) and Llama3.1-8B (bottom row) models.}
  \label{fig:context_ablation_studies_small_models}
  \end{figure}

\autoref{fig:context_ablation_studies_small_models} repeats the context and repair-loop ablation from \autoref{fig:context_ablation_studies} using the fine-tuned models instead. The same qualitative pattern holds: the repair loop provides most of its benefit when context is weak, and 1-hop relation lists remain the single most impactful context component, improving F1 by $\sim$40 points without repair for both models. Two differences from the frontier-model ablation stand out. First, the fine-tuned models start from a substantially higher no-context, no-repair baseline than the ablation in \autoref{fig:context_ablation_studies} would suggest for an untuned model of comparable size, reflecting that fine-tuning on PARSE traces teaches the model useful priors over Freebase's relation vocabulary even before any in-context schema is supplied. Second, demonstration count matters less for the fine-tuned models than for Opus-5: performance is already near its ceiling with a single demonstration and repair enabled, suggesting fine-tuning substitutes for some of the guidance that few-shot demonstrations otherwise provide at inference time.

\end{document}